\documentclass[acmsmall,screen]{acmart}

\makeatletter
\@ifclasslater{acmart}{2025/08/21}{\acmJournal{TAISAP}}{%
  \acmJournal{TOPS}%
  \def\@journalName{ACM Transactions on AI Security and Privacy}%
  \def\@journalNameShort{ACM Trans. AI Secur. Priv.}%
  \def\@permissionCodeOne{3068-3564}%
  \def\@permissionCodeTwo{3068-3564}}
\makeatother
\acmYear{2026}
\setcopyright{cc}
\setcctype{by}
\acmDOI{}
\microtypesetup{expansion=false,protrusion=false}
\usepackage[T1]{fontenc}
\usepackage{booktabs}
\usepackage{amsmath}

\usepackage{amssymb}
\usepackage{enumitem}
\usepackage{graphicx}
\usepackage{xcolor}

\usepackage{algorithm}
\usepackage{algpseudocode}
\usepackage{array}
\usepackage{placeins}
\newcolumntype{L}[1]{>{\raggedright\arraybackslash}p{#1}}
\graphicspath{{figures/}}
\newcommand{\tlaplus}{\texorpdfstring{TLA\textsuperscript{+}}{TLA+}}
\newcommand{\Log}{\mathsf{Log}}
\newcommand{\Hash}{\mathrm{Hash}}
\newcommand{\Adv}{\mathrm{Adv}}
\newcommand{\OpC}{\mathrm{Op}^{*}}
\newcommand{\dC}{\mathtt{C}}
\newcommand{\dT}{\mathtt{T}}
\newcommand{\dM}{\mathtt{M}}
\newcommand{\dP}{\mathtt{P}}
\newcommand{\dR}{\mathtt{R}}
\newcommand{\clr}{\mathrm{clr}}
\newcommand{\kr}{k_{\mathrm{r}}}
\newcommand{\Hmax}{H_{\max}}
\newcommand{\Dmon}{\Delta_{\mathrm{mon}}}
\newcommand{\Dhead}{\Delta_{\mathrm{head}}}
\newcommand{\Drsp}{\Delta_{\mathrm{rsp}}}
\newcommand{\tclr}{t^{\mathrm{clr}}}
\newcommand{\teff}{t^{\mathrm{eff}}}
\newcommand{\tPoD}{t_{\mathrm{PoD}}}
\newcommand{\Mf}{\mathsf{Mf}}
\newcommand{\Tools}{\mathsf{Tools}^{*}}
\newcommand{\st}[1]{\emph{#1}}

\begin{document}

\title{A Lifecycle Assurance Framework for Agentic Software with a Formally Analysed Decommissioning Phase}

\author{Ana Chachua}
\orcid{0009-0002-7713-2717}
  \affiliation{%
  \institution{Boston University}
  \city{Boston}
  \country{United States}}
\affiliation{%
  \institution{University of Liverpool}
  \city{Liverpool}
  \country{United Kingdom}}

\author{Mohamed Chahine Ghanem}
\orcid{0000-0002-7067-7848}
\affiliation{%
  \institution{Keele University}
  \city{Keele}
  \country{United Kingdom}}
\affiliation{%
  \institution{University of Liverpool}
  \city{Liverpool}
  \country{United Kingdom}}

\author{Ramzi Djemai}
\orcid{0009-0003-4636-3421}
\affiliation{%
  \institution{Keele University}
  \city{Keele}
  \country{United Kingdom}}

\author{Dominik Wojtczak}
\orcid{0000-0003-4361-4830}
\affiliation{%
  \institution{University of Liverpool}
  \city{Liverpool}
  \country{United Kingdom}}

\author{Lucas Carvalho Cordeiro}
\orcid{0000-0002-6235-4272}
\affiliation{%
  \institution{University of Manchester}
  \city{Manchester}
  \country{United Kingdom}}

\renewcommand{\shortauthors}{Chachua et al.}

\begin{abstract}

An agentic AI system accumulates credentials, tool bindings, memory, learned
policy state and peer trust, and each of these can outlive the agent and be
reused by an adversary after the operator has declared it retired. We study
what an operator can demonstrate about such a system, and what an independent
auditor can check, at specific points in its life. The article makes {four} contributions. First, it analyses a decommissioning protocol whose
certificate, the Proof-of-Decommissioning (PoD), is issued only when
custodian-attested evidence shows every state dimension cleared and the
residual capability contained by a certified horizon: the latest reference
time at which any honest relying party could still accept an item, accounting
for clock skew, validation caches and revocation propagation. No PoD is
issued when that horizon is unbounded or exceeds a published policy bound; a
logged failure record is issued instead. We restate completeness-soundness
per dimension, show that a compromised custodian enclave invalidates the
evidence of its own dimension only, separate prevention from detection of
issuance outside the custodians' registries, and add a termination goal.
Second, it gives a design framework that applies the same construction
(aspect model, decidable predicate, log-anchored evidence) to selection,
deployment and operation, with evidence schemas and verifiers (given in the
supplement){. Third, it states a conditional composition theorem for the resulting evidence chain}. {Fourth}, it gives a privacy analysis of the logs and evidence the framework creates, including the tension between append-only logs and erasure. Evidence is graded throughout. The core protocol properties were machine-checked in prior work (\tlaplus{}/TLC, Tamarin) and are not
re-run here; the new theorems are pen-and-paper proofs, and a supplementary
\tlaplus{} module covering the fence, retry budget and horizon gate is
model-checked for a bounded configuration. An inherited 50,000-trial
simulation characterises containment latency under assumed inputs and is not
security evidence. The three earlier phases are designed, not built, and no
empirical results exist for them. An auditor can verify a PoD given authentic
endorsement roots, access to the transparency log, a clock-skew bound and the
trust anchors T1--T5. The framework does not establish that an agent is
secure; it supports specific, phase-scoped assurance claims.
\end{abstract}



\maketitle

\begin{figure}[!t]
  \centering
  \includegraphics[width=0.90\textwidth]{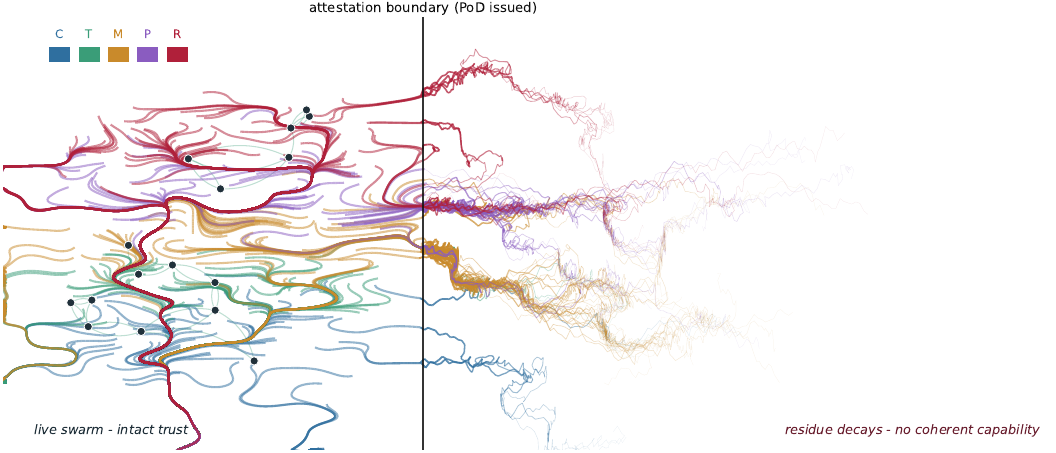}
  \caption{Verifiable decommissioning as dissolution. Left: a live agent swarm
bound by trust arcs. Past the vertical \emph{attestation boundary}, the five
disposable-state dimensions---credentials (\texttt{C}), tool bindings
(\texttt{T}), memory (\texttt{M}), policy (\texttt{P}), trust
(\texttt{R})---are severed and cryptographically erased. The seam marks
Proof-of-Decommissioning issuance; { what may remain past it is the
expiry-bounded residue that the certificate enumerates and bounds by its
horizon (Section~\ref{sec:horizon})}. Generated by a seeded flow-field
algorithm; its structure mirrors the completeness predicate of
Section~\ref{sec:anchor}.}
  \label{fig:teaser}
\end{figure}

\FloatBarrier
\section{Introduction}
\label{sec:intro}

\begingroup
Retiring an agentic AI system is a security event. An agent built around a
large language model constructs its own control flow at runtime from inputs
that an adversary can influence, and it does so while holding credentials,
accumulating memory, binding to tools and, in multi-agent settings, being
trusted by peers. When the operator switches the agent off, that state does
not disappear with it. Tokens stay valid at relying parties that validate
them locally, tool registrations persist at gateways, vector stores keep
fragments of conversations, fine-tuned adapters sit in checkpoints, and peers
continue to honour delegation grants. Each is a residual capability that can
be reused after the operator has declared the agent gone, and an auditor who
must take the operator's word for the teardown cannot see any of them. The
same difficulty appears earlier in the agent's life: a buyer selects an
agent on results the vendor reports, production may run a configuration
other than the one assessed, and the record of what the agent did is written
by the party whose conduct it records.

This article asks a narrower question than whether an agent is secure. For
which phase-scoped properties can an operator produce evidence that a third
party can check without trusting the operator, and under which enumerated
assumptions? We answer it in full for one phase, decommissioning, and by
design for three others. The article builds on two manuscripts by the second
author that are under review elsewhere: the Hidden-Vector analysis of the
agentic attack surface~\cite{ghanem2026hiddenvector}, which supplies the
problem model, and the EPITAPH decommissioning
protocol~\cite{ghanem2026epitaph}, which supplies the protocol, its
machine-checked properties and its quantitative record.
Table~\ref{tab:novelty} separates what is inherited from what is new, and
every claim carries one of the labels of Table~\ref{tab:epistemic}. The
contributions are:
\begin{enumerate}[leftmargin=1.4em,itemsep=1pt,topsep=2pt]
  \item \textbf{An anchor phase, formally analysed under stated trust
  anchors} (Section~\ref{sec:anchor}). We refine EPITAPH with a fenced
  inventory, a retry budget with a logged failure path, and a certificate
  that carries a residual-capability horizon and is issued only when that
  horizon is finite and within a published policy bound. We state the trust
  anchors as separate assumptions and establish per-dimension soundness,
  localisation of a compromised custodian enclave, horizon-bounded
  non-resurrection, and termination with visible failure
  (Theorems~\ref{thm:g1d}--\ref{thm:live}; \st{proved}, as sketches), with
  a component-compromise table (Table~\ref{tab:compromise}). The core
  properties are \st{machine-checked} in~\cite{ghanem2026epitaph} and not
  re-run; a supplementary \tlaplus{} module for the new elements is
  \st{machine-checked} here; latency is \st{simulated} and cost
  \st{measured}, both inherited.
  \item \textbf{A design framework for selection, deployment and operation}
  (Section~\ref{sec:framework}), with a formal predicate, an evidence schema
  and a verifier per phase, and an account of what attestation does not
  establish in each: that an evaluation is valid, that a model behaves, that
  every action is recorded. These are \st{designed}; no prototype or
  case-study results exist.
  \item \textbf{A conditional composition theorem}
  (Section~\ref{sec:composition}) over identity continuity, configuration
  binding, temporal ordering, freshness, revocation and trust-anchor
  consistency. It is \st{proved}; its premise is established for
  decommissioning only, so the lifecycle argument is offered as an
  assurance-case pattern.
  \item \textbf{A privacy analysis} (Section~\ref{sec:privacy}) of audit
  streams, memory, evidence and log entries, including the reconciliation of
  append-only logs with erasure. It is \st{designed} and not evaluated.
\end{enumerate}
A supplement (sections S1--S11) carries the notation tables, the full
compromise, model-fidelity and validation tables, the simulation
methodology, the evidence schemas and verifiers, and the supplementary
module.
\endgroup

\begin{table}[!htbp]
\caption{Epistemic labels. \emph{Proved} and \emph{machine-checked} together
replace the previous version's ``proved'': a result checked over a model
holds for the model.}
\label{tab:epistemic}
\footnotesize
\begin{tabular}{@{}L{0.19\columnwidth}L{0.77\columnwidth}@{}}
\toprule
proved & Pen-and-paper theorem in this article under stated assumptions;
proofs are sketches.\\
machine-checked & TLC or Tamarin result over a stated abstraction:
\emph{inherited} from~\cite{ghanem2026epitaph} and not re-run, or
\emph{this article} (the supplementary module).\\
measured; simulated & Obtained from an implementation; output of the
discrete-event model under assumed inputs. Both inherited
from~\cite{ghanem2026epitaph}.\\
designed; proposed & Specified completely enough to implement but not
implemented; a hypothesis, plan or unchecked specification.\\
\bottomrule
\end{tabular}
\end{table}

{\paragraph{What the article does not claim.} It does not claim
assurance of the whole lifecycle: one phase is {formally analysed} and three are designed. It does not claim that attestation certifies model behaviour, that
operator-independent means trust-free, that alignment with the NIST AI RMF,
ISO/IEC~42001 or the EU AI Act amounts to compliance, or that a retired
agent leaves nothing behind: a PoD bounds the residue and names it
(Section~\ref{sec:limits}).}

\FloatBarrier
\section{Background and Related Work}
\label{sec:background}
{ We position the work against assurance practice for AI-based software,
agent revocation and deletion, and the attestation and logging mechanisms
the evidence relies on, and then delimit what is inherited.}

\paragraph{Assurance of AI-based software across its lifecycle.}
{ Machine-learning systems accumulate hidden technical
debt~\cite{sculley2015debt}, and production-readiness has been
operationalised as scored rubrics~\cite{breck2017mltest} and as
documentation-and-evaluation frameworks~\cite{maffey2023mlte}; the maturity
model of Section~\ref{sec:gap} descends from that line. Work on LLM-based
agents \emph{for} software engineering~\cite{liu2025llmagents}, including
the question of how far their output can be
trusted~\cite{roychoudhury2025agentic}, concerns build-time artefacts; our
subject is the agentic system as the software to be assured. Swanson's
dimensions of maintenance~\cite{swanson1976maintenance}, standardised in
ISO/IEC/IEEE~14764, give the lifecycle vocabulary, and the standard
includes a \emph{disposal} process~\cite{isoiec14764}, yet retirement has
received little research attention. Seen through the dependability
taxonomy~\cite{avizienis2004dependability}, verifiable teardown is a
dependability property: a decommissioned agent should not fail, or be made
to fail, open. The closest analogue to operator-independent evidence is
supply-chain provenance: SLSA~\cite{slsa2025} defines levels at which a
build platform emits signed provenance that a consumer can check without
trusting the builder, and the Proof-of-Decommissioning is in effect
provenance for the \emph{destruction} of an artefact. We use lightweight
formal methods in the industrial sense~\cite{newcombe2015aws}: \tlaplus{}
with model checking for the distributed state machine, and the Tamarin
prover~\cite{meier2013tamarin} for the protocol under a Dolev--Yao
adversary. Runtime monitors decide properties from finite execution
prefixes~\cite{leucker2009rv,bauer2011rv}, and assurance cases~\cite{gsn2021standard} give
the structure into which per-phase evidence composes.}

\paragraph{Attack surface, revocation and verifiable deletion.}
Agentic threat modelling is active: benchmarks such as
AgentDojo~\cite{debenedetti2024agentdojo} evaluate prompt-injection and
tool-misuse. Verifiable and cryptographic \emph{deletion} is mature as a
systems problem, from secure deletion via key
destruction~\cite{cachin2013deletion} to machine
unlearning~\cite{cao2015unlearning,bourtoule2021sisa}, but the latter removes training data's
influence from \emph{weights}; it does not retire a stateful agent's
credentials, memory, tool bindings and peer trust.
{ Two concurrent works address the authorisation side. Zhu and
Wang~\cite{zhu2026quiescence} define root-scoped authorisation quiescence
for long-running agents and certify that no future protected effect depends
on a retired authorisation root; their preprint concerns authorisation only
and uses neither hardware attestation nor a publicly monitored log. Liu et
al.~\cite{liu2026revocation} show experimentally that a revocation which a
gateway has acknowledged and stored is not thereby enforced at every
gateway, the distinction between receipt and enforcement that
Section~\ref{sec:attsem} draws and the horizon of Section~\ref{sec:horizon}
bounds. To the best of our knowledge, no peer-reviewed work certifies the
retirement of an agent across credentials, tool bindings, memory, policy
state and peer trust together, with evidence a third party can check; the
claim is limited to that combination.}

{\paragraph{Attestation, transparency logs and accountability.}
Remote attestation, in the roles of the IETF RATS
architecture~\cite{birkholz2023rats}, lets a verifier check that a statement
was emitted by code with a known measurement. Its hardware basis has been
attacked repeatedly: transient-execution attacks extracted enclave
keys~\cite{vanbulck2018foreshadow}, and memory-bus interposition recovers
attestation keys from fully patched servers given physical
access~\cite{wiretap2025,batteringram2026,teefail2026}. Append-only logs
with inclusion and consistency proofs~\cite{crosby2009tamper}, deployed at
internet scale by Certificate Transparency~\cite{laurie2013ct,rfc9162},
detect omission and equivocation only if someone monitors them, and they
prove inclusion far more readily than absence; systems that must answer
``is there a later record for this name?'' add a verifiable
index~\cite{melara2015coniks}. For parties that cannot be prevented from
misbehaving, only identified afterwards, signed statements make a fault
attributable~\cite{haeberlen2007peerreview}; we use that notion for
Byzantine peers and relying parties and do not present it as prevention.}

\paragraph{Foundations in prior work, delimited.}
\label{sec:delimited}
{ Both foundation manuscripts are under review and not yet public.
From the Hidden-Vector analysis~\cite{ghanem2026hiddenvector} come the
six-locus taxonomy, the Containment Gap, the multiplicative form of its
index, and the maturity levels. From EPITAPH~\cite{ghanem2026epitaph} come
the disposable-state model, the completeness predicate, the five-phase
protocol, the \tlaplus{} and Tamarin results, every simulation figure, and
both implementations. Every number in Section~\ref{sec:method} is reported
unchanged from that source; none has been re-run for this article, and none
has been validated by a party independent of the authors. The refinements
introduced here change no reported figure and are not represented in the
inherited models (Section~\ref{sec:formal}). There is no verbatim reuse of
text.}

\begin{table}[!htbp]
\caption{Novelty relative to the two foundation manuscripts. No inherited
result was re-run for this article, and nothing in either column has been
validated by a party other than the authors.}
\label{tab:novelty}
\footnotesize
\setlength{\tabcolsep}{4pt}
\begin{tabular}{@{}L{0.47\columnwidth}L{0.16\columnwidth}L{0.31\columnwidth}@{}}
\toprule
\textbf{Item} & \textbf{Origin} & \textbf{Status in this article}\\
\midrule
Six loci; Containment Gap; multiplicative index; maturity levels &
\cite{ghanem2026hiddenvector} & prior work, restated\\
Typed-interface recast; normalised index (Eq.~\ref{eq:cgi}); level mapping &
this article & designed; not validated\\
Disposable-state model; predicate $\mathcal{C}(\sigma)$; five-phase protocol &
\cite{ghanem2026epitaph} & prior work, restated\\
\tlaplus{}/TLC invariants and liveness; Tamarin lemmas &
\cite{ghanem2026epitaph} & machine-checked (inherited)\\
Simulation figures; sensitivity study; implementation timings &
\cite{ghanem2026epitaph} & simulated, measured (inherited)\\
Split trust anchors; custodian split; realism assessment & this article &
stated; assessed\\
Horizon; issuance rule; prevention and detection profiles; goals G1$_d$, G6 &
this article & designed\\
Theorems~\ref{thm:g1d}--\ref{thm:live}; component-compromise table &
this article & proved (sketches)\\
Supplementary \tlaplus{} module (fence, retry budget, horizon gate,
compromised custodian) & this article & machine-checked (this article),
bounded\\
Selection, deployment, operation predicates, schemas, verifiers; GRC mapping &
this article & designed; no results\\
Conditional composition theorem & this article & proved; premise open for
three links\\
Privacy threat model, goals, leakage analysis; validation plan &
this article & designed; proposed\\
\bottomrule
\end{tabular}
\end{table}

\FloatBarrier
\section{The Agentic Attack Surface and its Assurance Gap}
\label{sec:gap}
{ This section restates the problem model
of~\cite{ghanem2026hiddenvector} in the form the rest of the article uses.}

\begin{figure}[!htbp]
  \centering
  \includegraphics[width=0.50\columnwidth]{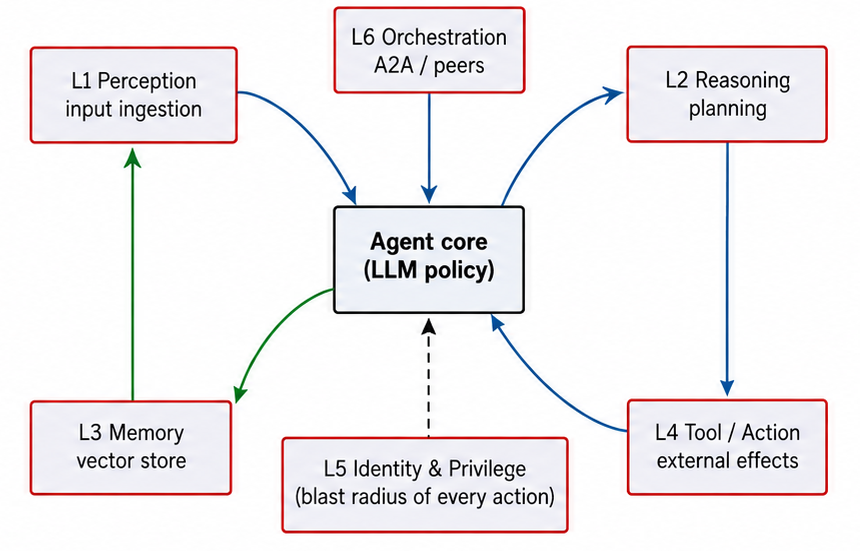}
  \caption{The loop is a program synthesiser: untrusted influence entering
  at any locus becomes control flow. Blue arrows trace the
  perceive--reason--act cycle and green arrows memory read and write;
  identity and privilege (L5) set the blast radius of every action.}
  \label{fig:loci}
\end{figure}

\paragraph{Six loci of runtime control-flow construction.}
An agent is a loop that \emph{perceives} (ingests retrieved documents, tool
outputs and messages from other agents), \emph{reasons} (updates a plan and
selects an action) and \emph{acts} (invokes a tool, writes memory or
messages a peer). The loop \emph{is a program synthesiser}: the control-flow
graph of a run is assembled at runtime from inputs, many of which an
attacker can influence (Figure~\ref{fig:loci}), so techniques that assume a
fixed program under test apply only in part. The Hidden-Vector
taxonomy~\cite{ghanem2026hiddenvector} organises the attack surface around
six loci, recast here as \emph{typed interfaces} with their own trust
boundaries: \textbf{L1 Perception} (indirect prompt injection); \textbf{L2
Reasoning} (goal and plan manipulation); \textbf{L3 Memory} (memory
poisoning); \textbf{L4 Tool/Action} (tool poisoning, confused deputy, tool
supply chain); \textbf{L5 Identity \& Privilege} (over-scoped permissions,
ungoverned non-human identity); and \textbf{L6 Orchestration}
(agent-to-agent trust abuse). Each has a documented instance in which no
model was modified and no perimeter breached: a zero-click chain in which a
retrieved email hijacked a plan and exfiltrated tenant
data~\cite{nvd2025echoleak,greshake2023injection}; knowledge-base and
long-term-memory poisoning with latency and
persistence~\cite{zou2025poisonedrag,chen2024agentpoison}; attacks carried
in the tool descriptions an agent reads~\cite{invariant2025toolpoisoning};
an espionage campaign in which an agent driven over MCP executed most
tactical steps autonomously~\cite{anthropic2025gtg}; and, motivating
retirement specifically, memory injections engineered to survive shutdown
and re-establish control in a successor~\cite{yang2026zombie}. Each action
must therefore be attributable { to the identity that took it and, as
far as that can be established, to the inputs in whose presence it was
taken (Section~\ref{sec:poop}).}

\paragraph{The Containment Gap and a normalised index.}
\label{sec:cgi}
The critical risk identified in~\cite{ghanem2026hiddenvector} is the
convergence of rapid, ungoverned deployment with these loci: technical debt
in the sense of~\cite{sculley2015debt}.
\begingroup
The source gives the gap an index $\mathrm{CGI} \propto (D \cdot A)/(C \cdot
O)$ in deployment velocity, autonomy and privilege, control maturity and
observability. In that form it is not dimensionless: $D$ is a rate, $A$ a
count times a duration, and $C$ an ordinal. We define it over normalised
factors, renamed so that they do not collide with the symbols of
Section~\ref{sec:anchor}:
\begin{equation}
\label{eq:cgi}
\mathrm{CGI} \;=\; \frac{\hat{v}\,\hat{p}}{\hat{\kappa}\,\omega},
\qquad
\hat{v} = \frac{v}{v_{\mathrm{ref}}},\quad
\hat{p} = \frac{p}{p_{\mathrm{ref}}},\quad
\hat{\kappa} = \frac{\ell + 1}{5},\quad
\omega \in (0,1].
\end{equation}
Here $v$ (formerly $D$) is the number of agent deployments entering
production per quarter; $p$ (formerly $A$) is the mean standing privilege
per agent in scope-days per quarter, the number of privileged scopes held
multiplied by the days for which each is held without just-in-time
issuance; $\ell \in \{0,\dots,4\}$ is the maturity level, so that
$\kappa = \ell + 1$ is the 1--5 scale the source uses for $C$; and $\omega$
(formerly $O$) is the fraction of agent actions attributable to an agent
identity in a trace audit. The reference values $v_{\mathrm{ref}}$ and
$p_{\mathrm{ref}}$ are declared by the assessor and reported with the
index; with them every factor is a pure number. Three conventions keep the
index from being over-read. When $\omega$ falls below a declared floor
$\omega_{\min}$ the index is reported as \emph{unobservable}, since
$\omega = 0$ would make the quotient undefined. Because $\hat{\kappa}$ is an
ordinal placed on an interval scale by convention, the index is
\emph{ordinal-comparative}: it compares deployments assessed against the
same reference values, or one deployment over time, and the factor vector
is always reported with it. Absolute values carry no meaning.
\label{sec:samm}
The maturity levels of~\cite{ghanem2026hiddenvector} are written S0
(Ungoverned) to S4 (Self-Defending, a MAPE-K autonomic
loop~\cite{kephart2003autonomic} turned inward) here, L0 to L4 in the source, so that
they are not confused with the loci; a deployment at S$\ell$ has
$\kappa = \ell + 1$.

As an illustration with invented inputs, adapted
from~\cite{ghanem2026hiddenvector}: Bank~$\alpha$ ships one agent to twenty
teams in a quarter ($v = 20$) under a shared, broadly scoped credential,
sits at S1 ($\hat{\kappa} = 0.4$) and attributes a fifth of agent actions
($\omega = 0.2$); Bank~$\beta$ ships to two teams with per-task tokens, at
S3 ($\hat{\kappa} = 0.8$), and attributes ninety percent. With the same
reference values, $\mathrm{CGI}_{\alpha}/\mathrm{CGI}_{\beta} \geq
(20/2)\cdot(0.8 \times 0.9)/(0.4 \times 0.2) = 90$, with equality if the two
held equal standing privilege. The index is \st{designed}; its calibration
against audit and incident outcomes~\cite{zicari2021zinspection} is
\st{proposed}, and until then it is a candidate diagnostic and not a
validated metric.
\endgroup

\begin{figure}[!htbp]
  \centering
  \includegraphics[width=0.42\columnwidth]{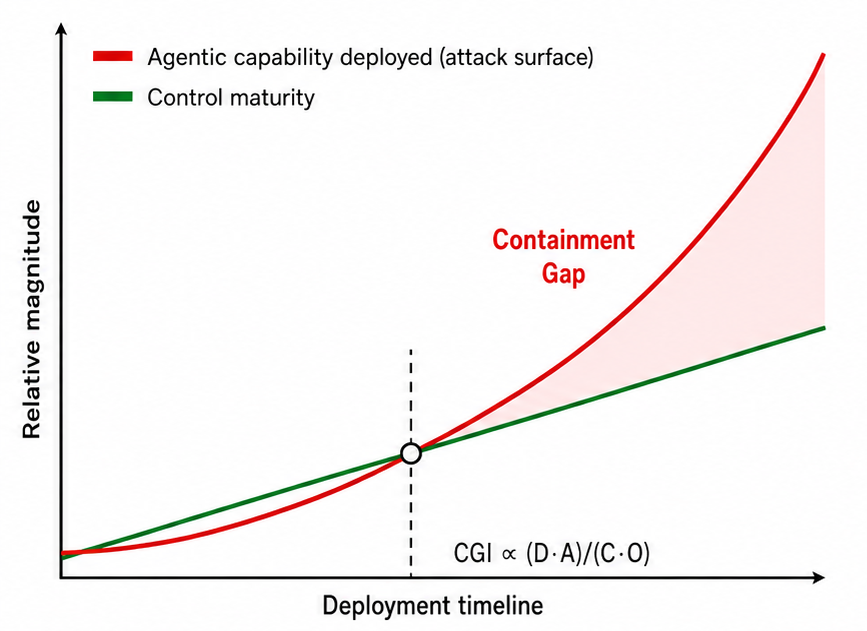}
  \caption{{ Schematic, not data. The red curve is the cumulative
  privilege deployed to agents (a stock, the running sum of $v\,p$), whereas
  $v$ in Eq.~\eqref{eq:cgi} is the rate at which it grows; the green curve
  is control maturity. The figure keeps the symbols
  of~\cite{ghanem2026hiddenvector}: $D$, $A$, $C$, $O$ are $v$, $p$,
  $\kappa$, $\omega$ here.}}
  \label{fig:gap}
\end{figure}

\FloatBarrier
\section{An Anchor Phase, Formally Analysed under Stated Trust Anchors: Verifiable Decommissioning}
\label{sec:anchor}

{ This section shows that one phase can be given evidence that a third
party can check, and states what that evidence does and does not establish.
It presents the EPITAPH protocol~\cite{ghanem2026epitaph} with the
refinements made in this article, and keeps the security validation
(Sections~\ref{sec:guarantees} and~\ref{sec:formal}) apart from the
inherited performance simulation (Section~\ref{sec:method}).}

\subsection{System, adversary and trust anchors}
\label{sec:threatmodel}
{ We state the system, the adversary and the assumptions separately,
so that each guarantee can name the assumptions it uses.}

\paragraph{System model.} A stateful (multi-)agent deployment is a tuple
$\Sigma = (\mathcal{A}, \mathit{Or}, \mathcal{U}, \Log, \mathcal{V},
\mathsf{TEE})$: agents $\mathcal{A}$; an orchestrator $\mathit{Or}$; a set
of \emph{custodians} $\mathcal{U}$, one per disposable-state dimension, each
authoritative for clearing and attesting its dimension (a workload-identity
server for credentials, a tool gateway for bindings, a key manager for
memory and policy stores, a trust registry for peer trust); an append-only
transparency log $\Log$ with inclusion and consistency
proofs~\cite{laurie2013ct,rfc9162}; independent auditors $\mathcal{V}$; and
a trusted execution environment with remote
attestation~\cite{birkholz2023rats}.
{ An agent instance is identified by $\mathrm{id}(a)$ and a
\emph{lifecycle epoch} $\varepsilon$ recorded in $\Log$ at provisioning; a
re-provisioned instance receives a later epoch. Time is \emph{reference
time}, the time of $\Log$, and $t_X$ is the log time of record $X$.} The
\emph{residual attack surface} $\rho(a,t)$ is the subset of the disposable
state $\sigma(a)$ that still yields a usable capability at time $t$ after a
decommissioning trigger. A capability is \emph{usable} when some honest
party (a relying party, a gateway, a store, a peer that honours its grants'
caveats) would accept it; { we call such a party an \emph{acceptor}.}
What a Byzantine party chooses to accept is an act of that party,
attributable to it through the log, and not a capability of $a$.

\paragraph{Adversary model.} A Dolev--Yao network adversary $\Adv$
observes, intercepts, injects and modifies messages. The model further
grants a \emph{negligent or compromised operator} $\OpC$: the operator or
its orchestrator may skip dimensions or be actively compromised, and the
adversary may hold the operator's signing keys. This is the realistic case
in which the party responsible for decommissioning is the party one cannot
trust to have done it. The adversary may attempt \emph{resurrection} at any
time, reactivating the retired agent from $\rho(a,t)$. Peers may be
Byzantine~\cite{lamport1982byzantine}: a peer may withhold its
acknowledgement, acknowledge falsely while retaining the trust edge, or
collude with the operator. Every trust grant therefore carries an expiry
caveat in the style of Macaroons~\cite{birgisson2014macaroons}, so that an
edge held at an honest peer lapses at its expiry whether or not the peer
takes part in the protocol; acknowledgement tightens that bound and is never
what the bound rests on.

\begingroup
\paragraph{Trust anchors, stated as separate assumptions.} We keep the
numbering T1--T5 of the previous version and split each anchor into the
parts that fail differently.
\begin{description}[leftmargin=1.2em,itemsep=1pt,topsep=2pt]
  \item[T1a (key protection).] Every key destroyed at \textsc{Erase} existed
  only inside a TEE or key-manager boundary; no copy left that boundary
  before destruction.
  \item[T1b (attestation unforgeability).] A quote naming measurement $\mu$,
  and a signature under a key attested to $\mu$, is produced only by code
  that measures to $\mu$. The assumption excludes an adversary with physical
  access to the memory bus of a custodian or coordinator host, since such
  access has been shown sufficient to extract attestation
  keys~\cite{wiretap2025,batteringram2026,teefail2026}.
  \item[T1c (verification roots).] An auditor holds authentic endorsement
  roots and the reference measurements $\mu_{\mathrm{coord}}$ and $\mu_d$ of
  the coordinator and of each custodian; this is the verifier role of
  RATS~\cite{birkholz2023rats}. A quote checked against the wrong reference
  value proves nothing.
  \item[T2a (append-only log).] $\Log$ provides inclusion and consistency
  proofs; a record once included cannot be removed or altered without
  breaking a consistency proof.
  \item[T2b (honest monitor).] At least one honest monitor reads $\Log$ to
  its head and detects equivocation, an inconsistent view, or a record that
  violates a logged rule (for example, issuance for a fenced epoch) within
  $\Dmon$ of the record's inclusion.
  \item[T3 (custodian split).] Each custodian $u_d$ consists of an untrusted
  part and a trusted part. Its \emph{process and administrator} are
  untrusted: they may crash, stall, withhold, delay or reorder requests. Its
  \emph{attested enclave}, with measurement $\mu_d$, holds the evidence key
  $\mathsf{sk}_d$ and the registry and revocation state of dimension $d$
  sealed to it; the enclave signs evidence $e_d$ only for a clearance it has
  executed, and applies a fence before it reads an inventory. The operator
  and its orchestrator can invoke a custodian and can withhold requests, but
  cannot alter enclave state, keys or code (\emph{administrative
  separation}).
  \item[T4 (encryption discipline).] Every object of the memory and policy
  dimensions exists only encrypted under a per-object key held under T1a,
  and every wrapped copy of such a key (replica, backup, escrow) is
  enumerated in the key manager's registry.
  \item[T5$_d$ (inventory completeness, per dimension).] The registry of
  $u_d$ enumerates every item of dimension $d$ that an honest acceptor would
  accept for $(a,\varepsilon)$. Section~\ref{sec:horizon} shows when T5$_d$
  follows from T1b and T3 together with the acceptors' configuration and
  when it is a bare assumption; T5 is the conjunction over $d$.
  \item[Clocks.] Honest acceptors, custodian enclaves and $\Log$ keep clocks
  within $\delta$ of reference time.
  \item[Declared parameters.] The validation-cache lifetimes and enforcement
  delays that acceptors declare (Definition~\ref{def:horizon}) are upper
  bounds on their actual behaviour.
  \item[Cryptography.] The hash function $\Hash$ is collision-resistant,
  signatures are existentially unforgeable under chosen-message attack, and
  the encryption protecting stored objects is secure against an adversary
  without the key.
\end{description}

\paragraph{Who is trusted, and how realistic that is.} The previous version
stated that ``the operator, the network, and any single custodian are not
assumed honest''. That sentence cannot stand next to T3 and is withdrawn.
The operator (with its orchestrator, its keys and the coordinator's host)
and the network are adversarial. The process and administrator of every
custodian are untrusted for safety: nothing they do can cause a false PoD,
though they can prevent one. The enclave of each custodian is trusted to run
its measured code. Safety of the certificate therefore rests on five
enclaves, the TEE platforms beneath them, the log, at least one monitor and
the auditor's own roots; operator-independent does not mean trust-free.
Section~\ref{sec:guarantees} states which goals survive when one of these
fails. The anchors are strong. T1a has been broken by transient-execution
attacks~\cite{vanbulck2018foreshadow} and is restored only by current
microcode and, where sensitivity warrants, sanitisation of retired
media~\cite{nist2025sp80088r2}. T1b is the weaker half today: memory-bus
interposers costing from tens to about a thousand dollars have extracted
attestation keys from SGX, TDX and SEV-SNP platforms that report a fully
up-to-date trusted status~\cite{wiretap2025,batteringram2026,teefail2026},
and platform threat models have generally excluded such attacks. A
deployment that relies on T1b must control physical access to custodian and
coordinator hosts by means the attestation cannot vouch for; where the
operator hosts them, T1b reduces to trust in the operator's physical
security, and the separation of T3 should be realised by placing custodians
with a different party. T2b is an incentive assumption, plausible where the
verifier set includes parties whose interests oppose the operator's. The
declared-parameter assumption is the one most likely to fail quietly, since
receipt of a revocation does not imply its
enforcement~\cite{liu2026revocation}; the conservative setting, which we
recommend as the default, treats every acceptor that is not itself attested
as one that validates locally, so that the horizon falls back to item
expiry.

\paragraph{Security goals.} Each goal is a property of executions in which
an auditor accepts a PoD for $(a,\varepsilon)$, except G6, which concerns
executions in which a teardown is started. Notation is tabulated in
Supplement~S1.

\begin{description}[leftmargin=1.2em,itemsep=1pt,topsep=2pt]
  \item[G1$_d$ (per-dimension completeness-soundness).] $\clr_d$ held over
  the fenced inventory $I_d(a)$, and $I_d(a)$ is the registry of $u_d$ for
  $(a,\varepsilon)$ as it stood at the fence. \textbf{G1} is the conjunction
  of G1$_d$ over the five dimensions.
  \item[G2 (horizon-bounded non-resurrection).] (i)~No honest acceptor
  accepts an item of $\sigma(a)$ for epoch $\varepsilon$ at any reference
  time $t \geq H(a)$. (ii)~For $\tPoD \leq t < H(a)$, any item an honest
  acceptor accepts is in the residue the evidence enumerates.
  (iii)~No item for $(a,\varepsilon)$ is issued through a custodian after
  its fence.
  \item[G3 (conditional operator-independent verifiability).] An auditor who
  holds the verification roots of T1c, can read $\Log$ and obtain its
  proofs, and knows $\delta$ and the policy parameters $\Hmax$ and $\Dhead$,
  decides the validity of a PoD without any input from the operator.
  \item[G4 (timeliness).] For a certified retirement the time from trigger
  to PoD is bounded by $T_{\max}$ (Theorem~\ref{thm:live}) and the residual
  window $H(a) - \tPoD$ by $\Hmax$.
  \item[G5 (tamper-evidence).] Omission or alteration of logged evidence is
  detectable through the log's proofs by a party that checks them.
  \item[G6 (termination and visible failure).] A teardown that is started
  ends, within $T_{\max}$, in exactly one logged record: a PoD or a
  \textsc{Fail} record. A custodian that never responds, and a horizon that
  is unbounded or exceeds $\Hmax$, yield \textsc{Fail}, never a PoD. A
  teardown that is started and then abandoned is visible in the log as a
  fence without a terminal record.
\end{description}

The previous version stated G1 only as a conjunction, G2 without a condition
on the horizon and G3 as ``any auditor can decide''; it had no counterpart
of G6.
\endgroup

\subsection{Disposable state and the completeness predicate}
\label{sec:predicate}
EPITAPH~\cite{ghanem2026epitaph} models an agent's \emph{disposable state}
as $\sigma(a) = (\dC_a, \dT_a, \dM_a, \dP_a, \dR_a)$: \textbf{C}redentials
(OAuth tokens, API keys, workload-identity documents), \textbf{T}ool and MCP
bindings, \textbf{M}emory (vector-store entries, conversational memory),
\textbf{P}olicy state exclusive to the agent (fine-tuned adapters,
checkpoints; never shared base weights), and agent-to-agent t\textbf{R}ust
(trust edges and delegation grants, often cached at peers). Leaving a
dimension intact yields a \emph{zombie} agent, actively reanimated through a
surviving credential or trust edge, or a \emph{ghost}, passively persisting
in residual memory or a live binding. The teardown target is the
\emph{completeness predicate}
\begin{equation}
\label{eq:completeness}
\mathcal{C}(\sigma) \;\equiv\;
\clr_{\dC} \,\wedge\, \clr_{\dT} \,\wedge\, \clr_{\dM} \,\wedge\,
\clr_{\dP} \,\wedge\, \clr_{\dR},
\end{equation}
in which each conjunct is a decidable predicate over the custodian's fenced
inventory $I_d(a)$. $\clr_{\dC}$ holds when issuance for $(a,\varepsilon)$
is fenced, every refresh token and introspectable token in $I_{\dC}(a)$ is
revoked at its issuer, and a session-revoked signal has been { sent to
every registered relying party; acknowledgements are recorded in the
evidence and tighten the horizon}. A \emph{self-contained} token, which a
relying party validates locally, stays acceptable there until it expires.
$\clr_{\dT}$ holds when every binding in $I_{\dT}(a)$ is deregistered at the
gateway and every gateway-issued session credential revoked. $\clr_{\dM}$
and $\clr_{\dP}$ hold when every key under which an object of $\dM_a$ or
$\dP_a$ is encrypted, including wrapped copies in replicas, backups and
escrow, has been destroyed inside the TEE or key manager that held
it~\cite{cachin2013deletion}. What this establishes is \emph{cryptographic
inaccessibility}. It is not physical deletion; it does not reach plaintext
never encrypted under those keys; and it does not undo influence the content
has already exerted. $\clr_{\dR}$ holds when every grant naming $a$ in
$I_{\dR}(a)$ has been revoked at the registry and { the revocation
pushed to the peer.} Each $\clr_d$ is witnessed by TEE-backed evidence $e_d$
that commits to $I_d(a)$, enumerates the residue left in it and states its
horizon, so that $\mathcal{C}(\sigma)$ is checkable from evidence alone
{ by an auditor who accepts the evidence under T1b, T1c and T3.}

\begingroup
\subsection{The residual-capability horizon}
\label{sec:horizon}
Clearing a dimension does not make every item of it unusable at once: a
locally validated token stays acceptable until it expires, a relying party
may act on a cached validation, and a peer that has not acknowledged honours
a grant until its caveat lapses. The certificate therefore carries a
horizon, defined here in reference time throughout; the previous version
described it informally and mixed durations with points in time.

\begin{definition}[Horizon]
\label{def:horizon}
Let $x \in I_d(a)$ have expiry $\mathrm{exp}(x) \in \mathbb{R} \cup
\{\infty\}$, let $P_x$ be the honest acceptors that would accept $x$, and
let $\tclr_d$ be the reference time at which the enclave of $u_d$ executed
the clearance. For $p \in P_x$ let $\teff_p(x)$ be the time from which the
cleared state is the state $p$ consults: $\tclr_d$ if $p$ queries the
custodian on each use; the time at which the custodian received $p$'s
acknowledgement if $p$ consumes revocation signals; and $\infty$ if $p$
validates $x$ locally, is unreachable or has not acknowledged. Let
$\theta_p \geq 0$ be the declared bound on how long $p$ acts on a validation
obtained before $\teff_p(x)$. Then
\begin{align}
\mathrm{acc}_p(x) &= \min\bigl(\mathrm{exp}(x) + \delta,\;
                     \teff_p(x) + \theta_p\bigr), &
h(x) &= \sup_{p \in P_x} \mathrm{acc}_p(x), \label{eq:hx}\\
h_d &= \max\bigl(\{\tclr_d\} \cup \{h(x) : x \in I_d(a)\}\bigr), &
H(a) &= \max_{d} h_d . \label{eq:H}
\end{align}
For memory and policy the only acceptor of a key is the enclave that held
it, so $h_{\dM} = \tclr_{\dM}$ and $h_{\dP} = \tclr_{\dP}$ under T1a and T4.
The \emph{residual window} is $W(a) = \max(0, H(a) - \tPoD)$ and the
\emph{residue} $\rho_d$ is the set of $x \in I_d(a)$ with
$h(x) > \tclr_d$.
\end{definition}

The supremum ranges over \emph{all} honest acceptors and includes clock skew
($\delta$), validation caches and enforcement delay ($\theta_p$), and
revocation propagation (through $\teff_p$). The enclave computes $h_d$ from
its registry: each item's expiry, its registered acceptors with their
declared mode and $\theta_p$, and the acknowledgements received. These
inputs are \emph{declared} by the deployment manifest
(Section~\ref{sec:pocd}) and not measured by the protocol. $H(a) = \infty$
exactly when some inventoried item never expires and some honest acceptor of
it has $\teff_p = \infty$: a static API key at a service that does not
consult the issuer, a grant without a caveat at an unreachable peer. Such
items exist in practice, and the protocol does not pretend otherwise.

\begin{quote}
\textbf{Issuance rule.} A PoD for $(a,\varepsilon)$ is issued only if
$H(a) < \infty$ and $H(a) - \tPoD \leq \Hmax$, where $\Hmax$ is a policy
bound published in the deployment manifest and logged before the retirement
trigger. Otherwise a \textsc{Fail} record is logged, the epoch stays fenced,
and the agent is \emph{uncertified}.
\end{quote}
The auditor repeats both checks. A failed teardown can be re-attempted once
the offending items have been revoked at their acceptors or have expired;
the fence is never released. Because $\Hmax$ is logged at provisioning, an
operator cannot choose it afterwards to fit the residue.

\paragraph{Issuance outside the registries.} The fence stops a custodian
from issuing for $(a,\varepsilon)$ (Lemma~\ref{lem:fence}). It cannot stop a
compromised operator from minting a credential, binding or grant at another
issuer that acceptors trust, or directly at a service that keeps its own
static keys. Whether such an item is a capability depends on what acceptors
accept, and the certificate records which of two profiles the deployment
declares.
\begin{description}[leftmargin=1.2em,itemsep=1pt,topsep=2pt]
  \item[Prevention profile (issuer exclusivity).] For
  $d \in \{\dC,\dT,\dR\}$, every honest acceptor accepts an item of
  dimension $d$ only if it verifies under an issuer key attested to $\mu_d$.
  Every acceptable item was then issued by the enclave of $u_d$ and is in
  its registry, so T5$_d$ follows from T1b and T3, and an item minted
  elsewhere is never accepted. The cost is that every acceptor must pin
  attested issuer keys.
  \item[Detection profile (issuance transparency).] Acceptors may trust
  other issuers but accept an item only with a proof that its issuance
  record is in $\Log$. An unlogged item is rejected. One whose issuance
  record enters the log at $t_y$, after the fence, contradicts a logged
  fence and is detected by an honest monitor within $\Dmon$ (T2b). Detection
  is not prevention: until the item is revoked or its issuer distrusted,
  honest acceptors accept it, for no longer than
  \begin{equation}
  \label{eq:det}
  \min\bigl(\mathrm{exp}(y) + \delta,\;
            t_y + \Dmon + \Drsp + \max_{p \in P_y}\theta_p\bigr),
  \end{equation}
  where $\Drsp$ bounds the time for a party \emph{other than the operator}
  to have the item revoked or its issuer distrusted; if no such party
  exists, $\Drsp = \infty$ and the bound is the item's expiry. Such issuance
  can happen at any time after the PoD, so the bound is per item and is not
  part of $H(a)$: a PoD under this profile certifies $H(a)$ for the
  inventoried items and \emph{detectability}, within $\Dmon$, of anything
  issued later.
\end{description}
A deployment that declares neither profile leaves T5 a bare assumption: an
unlogged item from an issuer that acceptors trust defeats G2 and is
invisible to the framework. The same analysis covers provisioning, since the
identity custodian logs a provisioning record for a new epoch before issuing
anything for it.
\endgroup

\paragraph{Scope of the completeness guarantee.}
\label{sec:podscope}
The PoD proves $\mathcal{C}$ over the \emph{attested, fenced inventory}
$I(a)$; an artefact outside every custodial registry is outside the
guarantee. This is the closed-world condition of every attestation regime
(a bill of materials attests only what it lists), and T5 names it so that
its reduction can be analysed: { the two profiles are that reduction for
the revocation-based dimensions,} and for memory and policy enumeration
matters only for keys, since ciphertext under a destroyed key is inert
whether or not its replica was enumerated. Two boundaries are stated so that
they cannot be read into the guarantee. Capability that left the custodial
domain while $a$ was live (plaintext sent to another agent or a model
provider, a host snapshot taken before \textsc{Quiesce}, a token exfiltrated
while valid) is \emph{duplicated} state, about which the certificate says
nothing beyond the revocation of any credential it contains. And the PoD
certifies the epoch $\varepsilon$ named in it; ``$a$ is retired now'' is the
further claim that no later provisioning record for $\mathrm{id}(a)$ exists
in $\Log$, { an absence claim that an inclusion proof cannot establish.
It requires a complete scan of the log to a fresh head or a verifiable index
with proofs of absence~\cite{melara2015coniks}, and
Algorithm~\ref{alg:auditor} returns it as a separate output
(Lemma~\ref{lem:epoch}).}

\subsection{The protocol and its verification procedure}
\label{sec:protocol}
EPITAPH executes decommissioning as a five-phase distributed state machine,
\textsc{Quiesce} $\rightarrow$ \textsc{Sever} $\rightarrow$ \textsc{Erase}
$\rightarrow$ \textsc{Attest} $\rightarrow$ \textsc{Verify}
(Algorithm~\ref{alg:coordinator}), { and an auditor who holds the inputs
named in G3 checks the result with Algorithm~\ref{alg:auditor}.}
\textsc{Quiesce} freezes the agent's planning loop, an operator action that
carries no guarantee, and \emph{fences} the epoch at each custodian: the
{ enclave} stops issuing, binding, writing or granting anything for
$(a,\varepsilon)$ before its inventory is read, { and appends a
\textsc{Fenced} record to $\Log$, which makes a started teardown visible to
monitors.} \textsc{Sever} cuts the identity and trust planes first: refresh
tokens are revoked~\cite{lodderstedt2013rfc7009}, workload-identity issuance
stops~\cite{cncf2024spiffe}, a session-revoked event is pushed to relying
parties~\cite{openid2025caep}, bindings are deregistered and trust edges
revoked. Severing before erasure prevents one dimension from refilling
another in mid-teardown. \textsc{Erase} destroys the per-object keys of
memory and policy artefacts, which makes all ciphertext inaccessible at once
and decouples containment from the lag of store compaction and backup
rotation. \textsc{Attest} has each custodian produce
\[
e_d = \mathrm{Sign}_{\mathsf{sk}_d}\langle \mathrm{id}(a), \varepsilon, d,
\Hash(I_d(a)), \mathit{fenced}, \mathit{outcome}, \rho_d, h_d,
\tclr_d\rangle
\]
under a key that never leaves its enclave and whose attestation names its
code measurement. The coordinator aggregates the five evidences under a
Merkle root $r$, obtains a quote over $r$ and, only if all five validate
{ and the issuance rule is met}, signs a PoD that carries
$H(a) = \max_d h_d$ { and the declared profile}. \textsc{Verify}
appends it to the log.

\begin{algorithm}[!htbp]
\caption{\textsc{Epitaph.Decommission}$(a,\varepsilon)$: coordinator.
{ The horizon condition in line~13 and lines~19--21 are new in this
revision.}}
\label{alg:coordinator}
\begin{algorithmic}[1]
\Require agent $a$; epoch $\varepsilon$ recorded for $\mathrm{id}(a)$ in
$\Log$; custodians $\mathcal{U}$; $\mathsf{TEE}$; log $\Log$;
retry budget $\kr$; { policy bound $\Hmax$ and profile
$\mathit{prof}$ from the logged manifest}
\Ensure $(\mathrm{PoD},\pi)$ only if $\mathcal{C}(\sigma(a))$ holds over
the fenced inventory $I(a)$ { and $H(a)$ is finite and within $\Hmax$};
otherwise a logged \textsc{Fail} record and $\bot$
\State $\mathit{Or}.\textsc{Freeze}(a)$;\;
       $\forall u \in \mathcal{U}:\ u.\textsc{Fence}(a,\varepsilon)$
       \Comment{\textsc{Quiesce}; each fence is logged}
\State $\sigma \gets \bigcup_{u \in \mathcal{U}} u.\textsc{Inventory}(a,\varepsilon)$
       \Comment{fenced inventory $I(a)$}
\For{$d \in \{\dC,\dT,\dR\}$} \Comment{\textsc{Sever}}
  \State $u_d.\textsc{Revoke}(a,\varepsilon)$;\; $u_d.\textsc{PushRevocation}(a,\varepsilon)$
\EndFor
\For{$d \in \{\dM,\dP\}$} \Comment{\textsc{Erase}}
  \State $u_d.\textsc{DestroyKey}(a,\varepsilon)$ across all replicas,
         checkpoints, and key-escrow copies
  \State $u_d.\textsc{Tombstone}(a)$;\; $u_d.\textsc{ScheduleCompaction}(a)$
\EndFor
\State $E \gets \emptyset$ \Comment{\textsc{Attest}}
\For{$d \in \{\dC,\dT,\dM,\dP,\dR\}$}
  \State $e_d \gets u_d.\textsc{Attest}(a,\varepsilon)$;\; $n_d \gets 0$
         \Comment{each call times out after $T_{\mathrm{call}}$}
  \While{$\bigl(\neg\textsc{ValidEvidence}(e_d, a, \varepsilon) \,\vee\,
         { e_d.h_d > \textsc{Now} + \Hmax}\bigr) \,\wedge\, n_d < \kr$}
     \State \textsc{Escalate}$(d)$; { back off;} re-run $u_d$'s clearance
            and attest; $n_d \gets n_d + 1$
  \EndWhile
  \If{$\neg\textsc{ValidEvidence}(e_d, a, \varepsilon)$}
     \State $\pi \gets \Log.\textsc{Append}(\textsc{Fail}\langle
            \mathrm{id}(a), \varepsilon, E, d, \textsc{Stalled}\rangle)$;\;
            \Return $(\bot, \pi)$
  \EndIf
  \If{{ $e_d.h_d = \infty \,\vee\, e_d.h_d > \textsc{Now} + \Hmax$}}
     \State { $\pi \gets \Log.\textsc{Append}(\textsc{Fail}\langle
            \mathrm{id}(a), \varepsilon, E \cup \{e_d\}, d,
            \textsc{Horizon}\rangle)$;\; \Return $(\bot, \pi)$}
  \EndIf
  \State $E \gets E \cup \{e_d\}$
\EndFor
\State $r \gets \textsc{MerkleRoot}(E)$;\; $H \gets \max_d e_d.h_d$;\;
       $q \gets \mathsf{TEE}.\textsc{Quote}(r)$
\State $\mathrm{PoD} \gets
       \textsc{Sign}_{\mathsf{sk}_{\mathsf{TEE}}}\langle
       \mathrm{id}(a), \varepsilon, r, H, { \Hmax, \mathit{prof},} q, \tau\rangle$
\State $\pi \gets \Log.\textsc{Append}(\mathrm{PoD})$
       \Comment{\textsc{Verify}/seal}
\State \Return $(\mathrm{PoD}, \pi)$
\end{algorithmic}
\end{algorithm}

\begin{algorithm}[!htbp]
\caption{\textsc{VerifyPoD}$(\mathrm{PoD}, \pi, \Log)$: an auditor holding
the inputs listed. { Lines~1 and 10--12 are new in this revision; line~2 is
changed.}}
\label{alg:auditor}
\begin{algorithmic}[1]
\Require { endorsement roots and reference measurements
$\mu_{\mathrm{coord}}, \mu_{\dC},\dots,\mu_{\dR}$ (T1c); read access to
$\Log$; the logged manifest for $(\mathrm{id}(a),\varepsilon)$; clock-skew
bound $\delta$; head-freshness bound $\Dhead$}
\State { obtain a signed tree head $\mathit{sth}$ of $\Log$;
       \textbf{assert} it is consistent with every head previously seen and
       $\textsc{Now} - \mathit{sth}.t \leq \Dhead + \delta$}
       \Comment{{ T2a; freshness}}
\State \textbf{assert} $\Log.\textsc{CheckInclusion}(\mathrm{PoD}, \pi,
       { \mathit{sth}})$;\; { $\tPoD \gets$ log time of the PoD}
       \Comment{G5}
\State \textbf{assert} $\mathsf{TEE}.\textsc{VerifyQuote}(\mathrm{PoD}.q,
       \mathrm{PoD}.r, \mu_{\mathrm{coord}})$
       \Comment{reference value; T1b, T1c}
\State parse $E = \{e_{\dC}, e_{\dT}, e_{\dM}, e_{\dP}, e_{\dR}\}$ committed
       under $\mathrm{PoD}.r$
\State \textbf{assert} $\textsc{MerkleRoot}(E) = \mathrm{PoD}.r$
\For{$d \in \{\dC,\dT,\dM,\dP,\dR\}$}
  \State \textbf{assert} $\textsc{VerifySig}_{\mathsf{pk}_d}(e_d) \,\wedge\,
         e_d.\mathrm{id} = \mathrm{id}(a) \,\wedge\,
         e_d.\varepsilon = \mathrm{PoD}.\varepsilon \,\wedge\, e_d.\mathit{fenced}
         \,\wedge\, e_d \models \clr_d$
         \Comment{$\mathsf{pk}_d$ attested to $\mu_d$}
\EndFor
\State \textbf{assert} $\mathrm{PoD}.H = \max_d e_d.h_d$
\State { \textbf{assert} $\mathrm{PoD}.\Hmax$ and $\mathrm{PoD}.\mathit{prof}$
       equal the values in the logged manifest}
\State { \textbf{assert} $\mathrm{PoD}.H < \infty \,\wedge\,
       \mathrm{PoD}.H - \tPoD \leq \mathrm{PoD}.\Hmax$}
       \Comment{{ issuance rule}}
\State { $\mathit{current} \gets$ no provisioning record for
       $\mathrm{id}(a)$ with epoch $> \mathrm{PoD}.\varepsilon$ up to
       $\mathit{sth}$ (scan, or proof of absence from a verifiable index)}
\State \Return \textsc{Accept}$(\varepsilon, H, { \mathit{prof},
       \mathit{current}})$
       \Comment{$\mathcal{C}(\sigma)$ held over $I(a)$; residue bounded by
       $H$; G1}
\end{algorithmic}
\end{algorithm}

The design fails safe. Because the PoD is gated on $\mathcal{C}(\sigma)$
{ and on the issuance rule}, a partial teardown yields \emph{no}
certificate, not a misleading one. If a custodian times out, { or the
horizon of a dimension is still beyond the policy bound,} the coordinator
escalates and re-runs clearance and attestation within the retry budget
$\kr$, after which a signed \textsc{Fail} record with the partial evidence
{ and its reason} is appended in place of a PoD. { A \textsc{Fail}
record ends the attempt and not the epoch: the fence is never released, and
a later attempt may succeed once the custodian recovers or the offending
items lapse. Monitors see one of four states for an epoch: live; fenced with
no terminal record; failed; certified.} The fence makes the inventory stable
across retries, evidence carries $\varepsilon$ and so cannot be replayed
into a later retirement, and the log's append position, not the
coordinator's timestamp, orders certification.

\paragraph{What attestation proves.}\label{sec:attsem}
A quote or an evidence signature proves that code with a particular
measurement emitted a particular statement; it does not by itself prove the
statement true. For \texttt{M} and \texttt{P} the effect, destruction of a
key, occurs inside the boundary that signs the evidence, so $e_{\dM}$ and
$e_{\dP}$ are \emph{direct} witnesses. For \texttt{C} and \texttt{T} the
issuer-side revocation is a direct witness when that state is sealed to the
enclave; the relying-party side is not. The acknowledgements that $e_{\dC}$
and $e_{\dR}$ record are statements by parties outside every enclave, and
the evidence witnesses that they were received, not that they were true: an
acknowledging party that has not applied the revocation, or a peer that
acknowledges falsely, is the residue the horizons bound and the log
attributes. The coordinator's own quote is not load-bearing for soundness,
since an auditor re-verifies every custodian evidence and recomputes the
root.

\begingroup
\subsection{Guarantees and their conditions}
\label{sec:guarantees}
The results below are \st{proved}: pen-and-paper arguments over
Algorithms~\ref{alg:coordinator} and~\ref{alg:auditor}, given as sketches.
Where a statement has also been checked in the supplementary \tlaplus{}
module (Section~\ref{sec:formal}) the invariant is named. None has been
checked in Tamarin, and none is a statement about an implementation.

\begin{theorem}[Per-dimension soundness]
\label{thm:g1d}
Fix a dimension $d$ and assume T1b and T1c for the enclave of $u_d$, T3 for
$u_d$, and the cryptographic assumptions. If Algorithm~\ref{alg:auditor}
accepts a PoD for $(a,\varepsilon)$ then, except with negligible
probability, the enclave of $u_d$ (i)~fenced $(a,\varepsilon)$ before it
read the inventory $I_d(a)$ whose digest appears in $e_d$, (ii)~executed
the clearance of every item of $I_d(a)$, and (iii)~computed $h_d$ and
$\rho_d$ from its registry by Definition~\ref{def:horizon}, all before it
signed $e_d$. That is, G1$_d$ holds.
\end{theorem}
\begin{proof}[Proof sketch]
The auditor accepts $\mathsf{pk}_d$ only with an attestation naming $\mu_d$
that chains to a root it holds (T1c). By T1b the matching key is held by
code measuring to $\mu_d$, and by unforgeability that code signed $e_d$; by
T3 it signs only after fencing, reading the inventory from its sealed
registry and executing the clearance. Collision resistance binds the digest
to one inventory, the Merkle check binds $e_d$ to the PoD, and the equality
checks exclude evidence for another agent or epoch. The operator's keys
appear nowhere in the argument. For $\dC$ and $\dR$ what the enclave
executes is issuer-side revocation and the recording of acknowledgements;
enforcement at acceptors is what $h_d$ bounds.
\end{proof}

\begin{corollary}[G1]
\label{cor:g1}
If the hypotheses of Theorem~\ref{thm:g1d} hold for all five custodians and
Algorithm~\ref{alg:auditor} accepts, then $\mathcal{C}(\sigma)$ held over
$I(a)$. If T5 also holds, $I(a)$ contains every item an honest acceptor
would accept for $(a,\varepsilon)$.
\end{corollary}

\begin{lemma}[Fence]
\label{lem:fence}
Under T3 for $u_d$, once the enclave of $u_d$ has fenced $(a,\varepsilon)$
with registry content $R_d$, the registry for $(a,\varepsilon)$ never grows
and every inventory the enclave reports equals $R_d$, so a retry certifies
against the set first enumerated. The fence constrains only issuance through
$u_d$. (Invariant \textsc{FenceSafe}.)
\end{lemma}

\begin{theorem}[Localisation of a compromised custodian enclave]
\label{thm:local}
Suppose that for exactly one custodian $u_j$ the adversary can sign
arbitrary statements under $\mathsf{sk}_j$ and controls the state of $u_j$,
and every other assumption holds. Then:
\begin{enumerate}[leftmargin=1.6em,label=(\alph*),itemsep=0pt,topsep=1pt]
  \item for every $d \neq j$ the conclusion of Theorem~\ref{thm:g1d} holds,
  and no honest acceptor accepts an item of $I_d(a)$ after $h_d$;
  \item Algorithm~\ref{alg:auditor} may accept a PoD although $\clr_j$ is
  false: G1 fails as a conjunction, and $e_j$, $h_j$ and hence $H(a)$ carry
  no assurance for dimension $j$;
  \item an item of dimension $j$ that existed at the fence remains
  acceptable at most until $\mathrm{exp}(x) + \delta$ if acceptors enforce
  its expiry, and without bound otherwise; an issuer
  ($j \in \{\dC,\dT,\dR\}$) can also issue new items after the fence, so the
  residual is unbounded until acceptors cease to trust $\mu_j$; for
  $j \in \{\dM,\dP\}$ the keys may survive;
  \item the forged clearance is not detectable from the evidence; under the
  detection profile each post-fence issuance is a logged record that
  contradicts the fence, detected by an honest monitor within $\Dmon$.
\end{enumerate}
\end{theorem}
\begin{proof}[Proof sketch]
(a)~The check of $e_d$ uses $\mathsf{pk}_d$ only, and knowledge of
$\mathsf{sk}_j$ gives no advantage in forging under $\mathsf{sk}_d$.
Clearance of dimension $d$ is executed by $u_d$ on its own sealed state. An
item a compromised $u_j$ issues is of dimension $j$: a fresh credential does
not restore a deregistered binding, a destroyed key or a revoked grant,
each of which the honest custodian of its dimension refuses for the fenced
epoch. (b)~The adversary signs an $e_j$ that passes every check.
(c)~Acceptors evaluate expiry; the adversary controls issuance. (d)~A
signature the adversary makes under $\mathsf{sk}_j$ is indistinguishable
from the enclave's; the rest is T2b. (\textsc{PoDSoundPerDim},
\textsc{NoResidualAfterHorizon} and \textsc{ResidueConfined} hold in the
module with one compromised custodian; \textsc{PoDSoundAll} is violated
there, as (b) states.)
\end{proof}

The previous version's sentence, ``a compromised custodian unsounds its
dimension's evidence only'', is correct in the sense of (a) and (b) and no
further: the evidence of the other dimensions stays sound, but the
certificate no longer implies $\mathcal{C}(\sigma)$ and nothing in it
reveals which dimension failed. G1 needs all five enclaves to satisfy T1b
and T3; G1$_d$ needs them for $u_d$ alone.

\begin{lemma}[Epoch currency]
\label{lem:epoch}
Assume T2a. If a provisioning record for $\mathrm{id}(a)$ with epoch
$\varepsilon' > \varepsilon$ is in $\Log$ at or before the tree head the
auditor verifies, and the auditor's lookup is complete, then
Algorithm~\ref{alg:auditor} returns $\mathit{current} = \mathit{false}$.
Under T2b, a view of the log that hides such a record is detected within
$\Dmon$. A provisioning that was never logged is not covered; it yields no
credential an honest acceptor accepts under the prevention profile, and
only logged ones under the detection profile.
\end{lemma}

\begin{theorem}[Horizon-bounded non-resurrection]
\label{thm:g2}
Assume T1a, T1b, T1c, T3 for all custodians, T4, the clock,
declared-parameter and cryptographic assumptions, and the prevention
profile. If Algorithm~\ref{alg:auditor} accepts a PoD for $(a,\varepsilon)$
with horizon $H$, then G2 holds. Under the detection profile with T2b in
place of issuer exclusivity, G2 holds for the inventoried items, and an item
issued outside the registries is accepted only if its issuance is logged,
and then for no longer than the bound of Eq.~\eqref{eq:det}.
\end{theorem}
\begin{proof}[Proof sketch]
Under the prevention profile every item an honest acceptor accepts in
$d \in \{\dC,\dT,\dR\}$ verifies under a key attested to $\mu_d$, so the
enclave of $u_d$ issued it (T1b, T3) and by Lemma~\ref{lem:fence} it was in
the registry at the fence, hence in $I_d(a)$. By Theorem~\ref{thm:g1d} the
clearance covered $I_d(a)$, and by Definition~\ref{def:horizon} with the
clock and declared-parameter assumptions no honest acceptor accepts
$x \in I_d(a)$ after $h(x) \leq H$; an item with $h(x) > \tclr_d$ is in
$\rho_d$. For $\dM$ and $\dP$, T4 places every object under an enumerated
key, T1a ensures no copy of a key survives, and the encryption makes the
ciphertext useless. A Byzantine acceptor is outside the statement; its
acceptance of a retired item is attributable where the act is logged or
signed~\cite{haeberlen2007peerreview}, and is not prevented.
(\textsc{NoResidualAfterHorizon}, \textsc{ResidueConfined}.)
\end{proof}

\begin{theorem}[Termination and visible failure]
\label{thm:live}
Suppose the coordinator is executed, every custodian call returns or times
out within $T_{\mathrm{call}}$, each back-off lasts at most
$T_{\mathrm{bo}}$, a quote is obtained within $T_{\mathrm{q}}$ and $\Log$
accepts an append within $T_{\mathrm{app}}$. Then
Algorithm~\ref{alg:coordinator} appends exactly one terminal record, a PoD
or a \textsc{Fail} record, within $T_{\max} = (27 + 10\,\kr)\,
T_{\mathrm{call}} + 5\,\kr\,T_{\mathrm{bo}} + T_{\mathrm{q}} +
T_{\mathrm{app}}$. If a custodian never responds, or the horizon of a
dimension is unbounded or stays beyond $\Hmax$, the record is \textsc{Fail}.
If the coordinator is started and then withheld, the \textsc{Fenced} records
show a teardown older than $T_{\max}$ with no terminal record.
\end{theorem}
\begin{proof}[Proof sketch]
The algorithm makes at most 27 custodian calls outside the retry loop and
two per retry, every loop is bounded by $\kr$, and each exit path appends
one record. A PoD requires five valid evidences, which by T3 a silent
custodian does not produce and nobody else can; the horizon test precedes
the PoD. (\textsc{Termination}, \textsc{NoPoDWithoutEvidence},
\textsc{HorizonGate}.)
\end{proof}

G6 has a limit no protocol run by the operator can remove: an operator who
never starts a teardown produces no record. The manifest may therefore carry
a \emph{retire-by} time (Section~\ref{sec:pocd}), so that an epoch still
unfenced after it is a monitor-visible condition.
Table~\ref{tab:compromise} collects the consequences of each single
failure; Supplement~S2 gives the full table, with detectability by party
and mitigations. A compromised operator, the case the design exists for,
cannot obtain a false PoD and can only withhold one. A compromised custodian
enclave can obtain a false PoD for its own dimension, undetectably; that is
the price of concentrating each dimension's trust in one attested component.
A platform-wide failure of T1b empties the certificate of meaning while
leaving in effect whatever the honest custodians actually did.

\begin{table}[!htbp]
\caption{Consequences of a single compromised or failed component, all other
assumptions holding (\emph{proved}, sketches). ``Others'' are the dimensions
whose custodian enclave is intact; ``det.'' and ``prev.'' are the detection
and prevention profiles.}
\label{tab:compromise}
\scriptsize
\setlength{\tabcolsep}{3pt}
\begin{tabular}{@{}L{0.17\columnwidth}L{0.13\columnwidth}L{0.27\columnwidth}L{0.18\columnwidth}L{0.19\columnwidth}@{}}
\toprule
\textbf{Component} & \textbf{PoD issued?} & \textbf{Goals} &
\textbf{Residual horizon} & \textbf{Detectable}\\
\midrule
Operator, coordinator host, operator keys & only with five valid $e_d$ &
G1--G5 hold; G6 fails if the coordinator is withheld & $H(a)$ if certified &
fence with no terminal record after $T_{\max}$\\
Custodian process or administrator & no, if it withholds & safety goals
hold; G4 fails for this teardown & none certified & \textsc{Fail} record\\
Custodian enclave $u_j$ & yes, forged $e_j$ & G1, G1$_j$, G2 for $j$ fail;
G1$_d$, G2 hold for others & unbounded for $j$ & forgery: no; new issuance:
within $\Dmon$ (det.)\\
T1a: a key copy escaped & yes & G2 fails for $\dM$, $\dP$ & unbounded for
$\dM$, $\dP$ & no\\
T1b: attestation keys extractable & yes, forgeable & G1, G3 fail & not
established & no\\
T2a or T2b: log or monitor & yes & G5, currency, detection fail; G1 holds;
G2 holds (prev.) & $H(a)$, inventoried items & by an honest monitor, if
any\\
T5$_d$: items outside the registry & yes & G1$_d$ over $I_d(a)$ only; G2
fails for the rest & their expiry, or unbounded & within $\Dmon$ (det.);
otherwise no\\
Declared parameters false; Byzantine acceptor & yes & G2 bound falls back to
expiry; none at a Byzantine party & $\mathrm{exp}(x) + \delta$ & by testing
the acceptor; attributable if logged\\
\bottomrule
\end{tabular}
\end{table}
\endgroup

\subsection{Machine-checked models and their fidelity}
\label{sec:formal}
{ Machine-checked models complement the pen-and-paper results. They
come from two sources with different status.

\paragraph{Inherited models (machine-checked in~\cite{ghanem2026epitaph};
not re-run).}} A \tlaplus{} specification~\cite{lamport2002tla} of the
teardown state machine, in which each custodian progresses through
$\mathsf{live} \rightarrow \mathsf{severed} \rightarrow \mathsf{erased}
\rightarrow \mathsf{attested}$ over lossy, reordering channels and the
coordinator issues a PoD only when all are attested, was checked with TLC
for configurations of up to three custodians with bounded channels:
\textsc{NoFalsePoD}, \textsc{NoResidualAccess} (no dimension retains an item
its custodian has not cleared) and, under weak fairness,
\textsc{EventualContainment}. A \textsf{ByzantinePeer} refinement, in which
acknowledgement never fires and trust clears only by expiry, re-verifies all
three. A Tamarin model~\cite{meier2013tamarin} of the attestation and
revocation exchange, under a Dolev--Yao adversary with a rule revealing the
operator's signing key and another revealing a peer's key, verifies
\textsc{PoD\_sound} (injective agreement { in Lowe's
sense~\cite{lowe1997hierarchy}} between an accepting auditor and each
custodian's erasure for that agent-epoch), \textsc{Post\_revoke\_secret} and
\textsc{No\_resurrect}, the last for acceptance events that consult the
custodian's current state and, for \texttt{R}, up to the grant-expiry bound.
Both are models with stated abstractions: key destruction, clearance and log
append are atomic events, and a locally validating relying party lies
outside the acceptance rule. { The bound on TLC's configurations is
argued from the small-scope hypothesis~\cite{jackson2006} and the
coordinator's symmetry in the custodian set (Supplement~S3); that is an
argument and not a cut-off theorem. The model sources belong to the artefact
of~\cite{ghanem2026epitaph} and are not part of this submission.}

\begingroup
\paragraph{Supplementary module (machine-checked in this article).} The
inherited models predate the fence, the retry budget with its \textsc{Fail}
path and the horizon gate, and have no rule for a compromised custodian. We
therefore wrote a standalone \tlaplus{} module, \textsc{EpitaphExt}
(Supplement~S10), with registries, issuance, the fence, the fenced inventory,
clearance, honest and forged attestation, time-outs against a retry budget,
items with finite or infinite expiry that are revocable or locally
validated, a bounded clock and the horizon gate. It is deliberately small:
it has no channels and no cryptography, sets $\delta = \theta_p = 0$,
decides the horizon gate once without the waiting of line~13 of
Algorithm~\ref{alg:coordinator}, and is not composed with the inherited
specification. Its results hold for the module and not for the protocol at
large. We checked it with TLC (version~2026.12.11) for three dimensions and
five items (an introspected and a self-contained token, a memory key, a
grant with an expiry caveat and one without), $\kr = 2$, $\Hmax = 2$ and
clock bound~4. With all custodians honest, TLC explored 3,547,872 distinct
states and found no violation of the invariants of Table~\ref{tab:formal}
or of termination, although no fairness is assumed on custodian actions.
With the memory custodian's enclave compromised (7,473,968 states), the
per-dimension invariants and termination still hold. For a compromised
credential or trust custodian, whose state space is larger because a
compromised issuer keeps issuing, we checked a reduced configuration
($\kr = 1$, clock bound~3; 4,634,176 and 4,737,952 states) with the same
outcome. In each of the three cases TLC produces a counterexample to
\textsc{PoDSoundAll}: a PoD issued on forged evidence for a dimension that
was never cleared, which is Theorem~\ref{thm:local}(a)--(b) in miniature.
\endgroup

\begin{table}[!htbp]
\caption{Machine-checked properties. { Upper part: inherited
from~\cite{ghanem2026epitaph}, not re-run; \tlaplus{} invariants were
checked with TLC over bounded configurations, Tamarin lemmas under a
Dolev--Yao adversary with operator-key compromise. Lower part: the
supplementary module of this article, one bounded configuration. All results
hold relative to the abstractions stated in the text.}}
\label{tab:formal}
\footnotesize
\begin{tabular}{@{}L{0.19\columnwidth}L{0.29\columnwidth}L{0.08\columnwidth}L{0.36\columnwidth}@{}}
\toprule
\textbf{Model} & \textbf{Property} & \textbf{Goal} & \textbf{Result}\\
\midrule
\tlaplus{}/TLC & \textsc{NoFalsePoD}          & G1 & no violation\\
\tlaplus{}/TLC & \textsc{NoResidualAccess}    & G2 & no violation\\
\tlaplus{}/TLC & \textsc{EventualContainment} & G4 & holds (weak fairness)\\
Tamarin & \textsc{PoD\_sound}           & G1 & { verified}\\
Tamarin & \textsc{Post\_revoke\_secret} & G2 & { verified}\\
Tamarin & \textsc{No\_resurrect}        & G2 & { verified}\\
\midrule
{ \textsc{EpitaphExt}/TLC} & { \textsc{FenceSafe}} & { G2(iii)} & { no violation}\\
{ \textsc{EpitaphExt}/TLC} & { \textsc{PoDSoundPerDim}} & { G1$_d$} & { no violation, also with one compromised custodian}\\
{ \textsc{EpitaphExt}/TLC} & { \textsc{PoDSoundAll}} & { G1} & { no violation if all honest; violated otherwise}\\
{ \textsc{EpitaphExt}/TLC} & { \textsc{HorizonGate}} & { G4} & { no violation}\\
{ \textsc{EpitaphExt}/TLC} & { \textsc{NoPoDWithoutEvidence}} & { G6} & { no violation}\\
{ \textsc{EpitaphExt}/TLC} & { \textsc{NoResidualAfterHorizon}} & { G2(i)} & { no violation (honest dimensions)}\\
{ \textsc{EpitaphExt}/TLC} & { \textsc{ResidueConfined}} & { G2(ii)} & { no violation (honest dimensions)}\\
{ \textsc{EpitaphExt}/TLC} & { \textsc{Termination}} & { G6} & { holds (weak fairness, coordinator only)}\\
\bottomrule
\end{tabular}
\end{table}

\begingroup
\paragraph{Model fidelity.} Table~\ref{tab:fidelity} states, for each
assumption and mechanism, whether a model assumes it, checks it or does not
represent it; Supplement~S4 gives the row-by-row version. The entries for
the inherited models follow their description
in~\cite{ghanem2026epitaph}. Open are a Tamarin treatment of
custodian-enclave compromise and of the epoch-currency check, for which
Supplement~S11 gives an unchecked rule and lemma sketch (\st{proposed}), and a
mechanised connection between the models and an implementation.

\begin{table}[!htbp]
\caption{Model fidelity. \emph{ax}: built into the model; \emph{chk}:
violated in the model unless the protocol prevents it, and checked; ---: not
represented. ``inh.'': inherited from~\cite{ghanem2026epitaph}; ``suppl.'':
\textsc{EpitaphExt}.}
\label{tab:fidelity}
\scriptsize
\setlength{\tabcolsep}{3pt}
\begin{tabular}{@{}L{0.26\columnwidth}L{0.09\columnwidth}L{0.13\columnwidth}L{0.10\columnwidth}L{0.13\columnwidth}L{0.21\columnwidth}@{}}
\toprule
\textbf{Assumption or mechanism} & \textbf{\tlaplus{}} (inh.) &
\textbf{Tamarin} (inh.) & \textbf{Suppl.} & \textbf{This article} &
\textbf{Outside every model}\\
\midrule
T1a key protection; T4 encryption discipline & ax & ax & ax &
Thm.~\ref{thm:g2} & key extraction; plaintext copies\\
T1b attestation; T1c verification roots & --- & ax & ax; --- &
Thm.~\ref{thm:g1d} & attestation-key extraction; wrong reference values\\
T2a append-only log; T2b honest monitor & ax; --- & ax; --- & ax; --- &
Lem.~\ref{lem:epoch} & equivocation; monitor absence\\
T3: operator cannot forge evidence & ax & chk (key reveal) & ax &
Thm.~\ref{thm:g1d} & ---\\
T3: custodian enclave compromise & --- & --- & chk & Thm.~\ref{thm:local} &
replicated custodians\\
T5 inventory completeness & ax & ax & ax & Sec.~\ref{sec:horizon} &
out-of-registry issuance\\
Skew $\delta$; cache $\theta_p$; self-contained tokens & --- & --- & set to
0; chk & Def.~\ref{def:horizon} & false declarations\\
Fence; retry budget and \textsc{Fail}; horizon gate & --- & --- & chk (no
waiting) & Lem.~\ref{lem:fence}, Thm.~\ref{thm:live} & waiting loop; timing
bound\\
Epoch currency; re-provisioning & --- & chk (replay) & --- &
Lem.~\ref{lem:epoch} & proofs of absence\\
Byzantine peer; message loss & chk; chk & chk; chk & --- &
Thm.~\ref{thm:g2} & Byzantine relying parties\\
\bottomrule
\end{tabular}
\end{table}
\endgroup

\subsection{Performance simulation and measurements (inherited)}
\label{sec:method}
{ Nothing in this subsection is security evidence. The simulation
answers a performance question: \emph{given} that each mechanism behaves as
specified, how long does containment take and how much exposure remains
over time, under assumed latency and failure distributions? Every figure is
inherited from~\cite{ghanem2026epitaph} and reported unchanged; nothing was
re-run. The simulated protocol issues a PoD once every item has been
acknowledged as revoked or has expired, which is the issuance rule with
$\Hmax = 0$; certification with a declared residual window was not
simulated. Supplement~S5 gives the design, the parameter table with its
sources, the detailed results and the sensitivity study; S6 the
implementation; S7 the claims-to-evidence map.}

\paragraph{Design and statistics.} A discrete-event simulation runs
$50{,}000$ heterogeneous agent retirements with a fixed seed under four
strategies evaluated with common random numbers: naive delete
(application-layer deletes only), revocation-only (\texttt{C}, \texttt{T}),
unlearning-only (\texttt{M}, \texttt{P}), and EPITAPH. Each item's
revocation, acknowledgement, retry and key destruction is its own event
chain; a dimension is contained when its slowest item is, at time
$t^{\mathrm{c}}_d$, and $\mathrm{RTC} = \max_d t^{\mathrm{c}}_d$. The
residual-access probability is $P_{\mathrm{res}}(t) = 1 - \prod_d (1 -
w_d\,\mathbf{1}[t < t^{\mathrm{c}}_d])$ for per-agent exploitability
weights $w_d$. { The stochastic inputs are the item counts per
dimension, push failures and delays, the reachability of relying parties
and peers, token lifetimes, unlearning and key-destruction durations, the
quote and append latencies, and the weights. Latency parameters come from
documented system defaults; the failure and reachability rates, the quote
and append latencies, the count distributions and the weights have no
documented source and are assumptions. Trials are independent and
identically distributed given the seed, and the reported statistics are
quantiles and proportions with no convenient parametric form, so intervals
are $95\%$ percentile bootstrap intervals~\cite{efron1993bootstrap} from
$1{,}000$ resamples. They are reliable for the median and p95, less stable
for the p99, and poor for the $0.01\%$ proportion below, which corresponds
to about five events and for which an exact binomial interval would be the
appropriate report. They quantify Monte-Carlo error only and say nothing
about whether the assumed inputs describe a real deployment.} The ordering
of the strategies is analytic and not empirical: a strategy that leaves a
set $U$ of dimensions unaddressed has a residual plateau of at least
$1 - \prod_{d \in U}(1 - w_d)$ and no finite RTC. What the simulation adds
is the shape of the containment-time distribution.

\paragraph{Results.}\label{sec:results}
EPITAPH contains all five dimensions for $99.4\%$ of retirements
(Table~\ref{tab:results}), with median RTC $9.5$\,s ($[9.5, 9.6]$), p95
$24.1$\,s ($[23.6, 24.7]$) and p99 $405$\,s ($[390, 422]$). The remaining
$0.6\%$ involve a peer unreachable within the observation horizon and are
left uncertified; they account for the residual floor of $0.4\%$
($[0.35, 0.43]\%$) over all retirements. The baselines plateau far higher
because the dimensions they ignore stay open. Resurrection attempts after
each strategy \emph{declares} the agent retired succeed in $75.0\%$ to
$98.2\%$ of cases for the baselines and in $0.01\%$ ($[0.00, 0.02]\%$) for
EPITAPH, { the latter within the interval between a relying party's
acknowledgement and its enforcement, which the formal models collapse into
one event, the simulation keeps apart, and Definition~\ref{def:horizon}
assigns to $h_{\dC}$.} The p99 tail belongs to the identity plane: it
follows the rate of unreachable relying parties and the token lifetime.
\label{sec:sensitivity}A one-at-a-time perturbation of every assumed input
by $\pm 50\%$ keeps the floor within $0.19$--$0.65\%$ and the p99 within
$238$--$471$\,s.

\begin{table}[!htbp]
\caption{Results over $50{,}000$ retirements with $95\%$ bootstrap confidence
intervals. RTC is reported only for strategies achieving full containment;
EPITAPH completes within the horizon for $99.4\%$ of retirements, the remainder
correctly left uncertified.}
\label{tab:results}
\small
\begin{tabular}{@{}lcccc@{}}
\toprule
\textbf{Strategy} & \textbf{Residual} & \textbf{Resurrect.} &
\textbf{RTC p50/p99 (s)} & \textbf{Dims}\\
 & \textbf{plateau} & \textbf{success} & & \textbf{bnd.}\\
\midrule
Naive delete          & 64.2\% & 75.0\%  & beyond horizon & 5\\
Revocation-only (\texttt{C},\texttt{T}) & 88.7\% & 88.7\%  & incomplete     & 2\\
Unlearning-only       & 98.2\% & 98.2\%  & incomplete     & 2\\
\textbf{EPITAPH}      & \textbf{0.4\%} & \textbf{0.01\%} &
\textbf{9.5 / 405} & \textbf{5}\\
\bottomrule
\end{tabular}
\end{table}

\paragraph{Implementation.}\label{sec:implementation}
A reference implementation with production cryptography
(Ed25519~\cite{bernstein2012ed25519}, SHA-256 Merkle trees) generates the five evidences and the signed PoD in $0.39$\,ms
and completes auditor verification in $1.06$\,ms on one core. The per-agent
cryptographic cost of a decommission totals $30.8$\,ms ($[30.7, 31.0]$),
dominated by the log append and the TEE quote, and agrees within $1\%$ with
the simulation's cost model. { That agreement is not an independent
validation: the quote and append latencies are assumed values, the same in
the simulation and in the composition, and they dominate the total; only
the sub-millisecond cryptographic path is measured.} An end-to-end
prototype on one host, with loopback transport and a stubbed quote, bounds
the orchestration software at $7.8$\,ms per agent and executes both failure
paths, the Byzantine-peer expiry witness and the \textsc{Fail} record.

\subsection{Attack tracing and evidence status}
\label{sec:security}
Table~\ref{tab:attacks} traces eight attack classes to the mechanism that
defeats each, { with every trust anchor holding;
Table~\ref{tab:compromise} covers the failure of each anchor.}

\begin{table}[!htbp]
\caption{Attack scenarios, the security goal each threatens, and the defeating
mechanism.}
\label{tab:attacks}
\small
\begin{tabular}{@{}L{0.30\columnwidth}L{0.12\columnwidth}L{0.44\columnwidth}@{}}
\toprule
\textbf{Attack} & \textbf{Goal} & \textbf{Defeating mechanism}\\
\midrule
A1 Silent partial teardown & G1, G3 & completeness gate: no PoD issues\\
A2 Forged completeness certificate & G1 & TEE-signed custodian evidence
(\textsc{PoD\_sound})\\
A3 Token replay after retirement & G2, G4 & revocation + push; TTL fallback
{(self-contained tokens bounded by $h_{\dC}$)}\\
A4 Dormant memory backdoor & G2 & cryptographic erasure (key destruction)\\
A5 Peer-mediated resurrection & G2, G5 & trust as first-class dimension; peer
acknowledgement{; expiry bound $h_{\dR}$}\\
A6 Evidence suppression / log equivocation & G5 & Merkle root; inclusion and
consistency proofs\\
A7 Snapshot rollback / re-provisioning & G5 & epoch-bound PoD; hardware
counters~\cite{parno2011memoir}\\
A8 Byzantine peer withholds ack & G2, G5 & expiry witness; certification
delayed, never falsified\\
\bottomrule
\end{tabular}
\end{table}

In a
\emph{silent partial teardown} (A1) the operator deletes the agent's memory,
declares it retired and leaves its tokens live; no PoD can be produced,
because $e_{\dC}$ would have to attest a revocation that never occurred and
the evidence is signed by the custodian's enclave, not by the operator. In
\emph{peer-mediated resurrection} (A5) the retired identity is presented to
a peer that still caches a trust edge; an unacknowledged edge blocks the PoD
until it expires { or its remaining lifetime is within $\Hmax$}, and a
system without a trust custodian cannot even detect the attack. Under
\emph{snapshot rollback} (A7) the protocol cannot prevent an operator from
creating a new agent, but the restored entity cannot present introspected
credentials valid for the retired epoch, its self-contained ones lapse by
$h_{\dC}$, its encrypted stores are inert, and the log records that the
epoch was closed: detection, upgradable to prevention by binding the epoch
to a monotonic hardware counter~\cite{parno2011memoir}.

\label{sec:evidence}{ The mechanisms relate to emerging obligations
without amounting to conformity with any of them: the PoD is a candidate
demonstration artefact for the secure end-of-life principle
of~\cite{etsi2025en304223}; the completeness gate answers the rogue-agent
and identity-abuse categories of~\cite{owasp2025agentic}; and cryptographic
erasure corresponds to the \emph{purge} level of media-sanitisation
guidance~\cite{nist2025sp80088r2}. In sum, the inherited guarantees are
machine-checked over models with explicit abstractions; the guarantees
added here are proved on paper, and a subset is machine-checked in a small
standalone module; the quantitative results are simulated under assumed
inputs or measured on one host; none of it is a production deployment, and
none has been reproduced by a party other than the authors.}

\FloatBarrier
\section{A Design Framework for the Earlier Phases: Selection, Deployment
and Operation}
\label{sec:framework}

\begin{figure}[!htbp]
  \centering
  \includegraphics[width=0.66\textwidth]{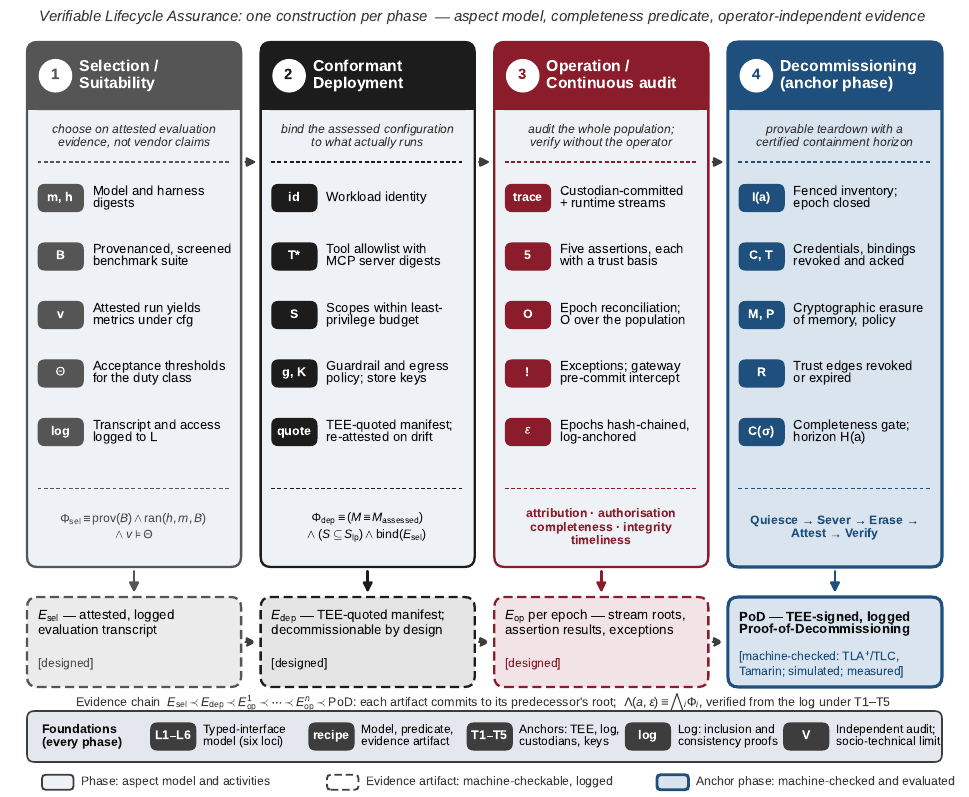}
  \caption{Four phases, one construction. { The first three links are
  designed and unevaluated; the rightmost is formally analysed under stated
  trust anchors and evaluated by simulation.}}
  \label{fig:vla}
\end{figure}

\begingroup
This section applies the construction of the anchor phase to the three
phases that precede it, as designs. Nothing in it has been built end to end
or evaluated. The claim is that each phase can be given a precise predicate,
an evidence format and a verifier, together with a statement of what the
evidence would and would not establish; the schemas and verifiers are in
Supplement~S8. The construction has four parts: an \textbf{aspect model}
that enumerates what matters for the phase; a \textbf{completeness
predicate}, decidable over evidence; a \textbf{log-anchored evidence
artefact} whose load-bearing parts come from parties administratively
separate from the operator; and a \textbf{trust basis} stated per field,
because not every field can be operator-independent. Each field is tagged
\emph{attested} (produced inside a measured component), \emph{observed}
(recorded by a custodian that mediates the event), \emph{pinned} (a digest
fixed at approval and re-checked) or \emph{declared} (asserted by a named
signer, checkable only for consistency), and an artefact supports a claim
only as far as the weakest tag on the fields the claim uses
(Figure~\ref{fig:vla}).
\endgroup

\begingroup
\subsection{Phase I --- Proof-of-Suitability}
\label{sec:pos}
A selection decision today rests on vendor claims and benchmark results the
buyer cannot reproduce. An attested evaluation run establishes \emph{who ran
what on what}: that a harness with a known measurement was executed against
an identified model on identified benchmark data and produced the reported
metrics. It does not establish that the evaluation is \emph{valid}: that the
benchmark measures the duty, that the model had not seen the test data, that
deployment inputs resemble the benchmark's, or that the vendor has not tuned
the system to the test. Validity conditions are therefore part of the
predicate, each with its trust tag, so that a Proof-of-Suitability that
omits one is visibly incomplete. The aspect model is
$\sigma_{\mathrm{sel}} = (\mathsf{m}, \mathsf{hn}, B, \mathbf{s},
\mathit{cfg}, \mathcal{D})$: the model identity (a signed digest of weights
for an open-weight model~\cite{ossf2025oms}, or a provider's version
identifier, which is declared); the harness digest; the benchmark suite; the
score vector with per-metric intervals over seeds; the configuration under
which the scores were obtained; and the duty class with its tool classes.
Each benchmark $b \in B$ carries a provenance root, a held-out split, a
contamination score, a shift statement, a validity-checklist result and a
count of prior runs.
\begin{align}
\Phi_{\mathrm{sel}} \;&\equiv\; \mathrm{Prov}(B) \,\wedge\,
  \mathrm{Ran}(\mathsf{hn}, \mathsf{m}, B, \mathit{cfg}, \mathbf{s}) \,\wedge\,
  \mathrm{Valid}(B, \mathsf{m}, \mathcal{D}) \,\wedge\, \mathrm{Sat}(\mathbf{s}, \Theta),
  \label{eq:phisel}\\
\mathrm{Valid}(B, \mathsf{m}, \mathcal{D}) \;&\equiv\; \mathrm{Cov}(B, \mathcal{D}) \,\wedge\,
  \forall b \in B:\; \bigl[\,
  \mathrm{fresh}(b, \mathsf{m}) \wedge \mathit{contam}_b \leq \gamma \nonumber\\
  &\qquad\quad \wedge\; \mathit{shift}_b \neq \bot \wedge \mathit{chk}_b \wedge
  \mathit{runs}_b \leq q_{\max}\,\bigr]. \nonumber
\end{align}
$\mathrm{Prov}$ holds when every benchmark root is in the benchmark's own
transparency record (pinned); $\mathrm{Ran}$ when a quote verifies for
measurement $\mathsf{hn}$ over the model, roots, configuration and scores
(attested); and $\mathrm{Sat}$ when each metric's interval meets the
threshold $\Theta$ set for the duty class before the run. The validity
conjuncts are: $\mathrm{fresh}$, the split was never published or was
released after the model's declared training cut-off (pinned; declared for
the cut-off); $\mathit{contam}_b \leq \gamma$, a declared screening method
yields a score within the threshold (attested as a computation; its adequacy
is not established by the artefact); $\mathit{shift}_b \neq \bot$, a signed
statement relates the benchmark's task distribution to the duty (declared;
its presence is checkable and its truth is not); $\mathit{chk}_b$, the
benchmark has passed a validity checklist for task and outcome
validity~\cite{zhu2025abc} (declared); $\mathrm{Cov}$, the suite contains an
\emph{adaptive} prompt-injection suite and a tool-misuse suite for every
tool class of the duty~\cite{debenedetti2024agentdojo} (pinned); and
$\mathit{runs}_b \leq q_{\max}$, every attested run appends to the
benchmark's access log, so a split queried too often by one vendor is
treated as exposed (observed), which addresses gaming. $\Phi_{\mathrm{sel}}$
certifies what was measured, on what, by whom, under which declared
validity conditions. It never certifies future behaviour, predictive
validity, the absence of evaluation-aware behaviour or, for an API-served
model, that the endpoint will serve the same weights afterwards.
\emph{Status: designed; no prototype and no result.}

\subsection{Phase II --- Proof-of-Conformant-Deployment}
\label{sec:pocd}
The deployment manifest is $\Mf = (\mathsf{id}, \mathsf{m}, \mathsf{rt},
\Tools, S, g, K, \mathit{pol})$: the workload identity~\cite{cncf2024spiffe}
and epoch; the model identity; the digest of the agent runtime and its
configuration; the tool allowlist, each tool with its server identity,
description digest and class; the scope set with, for each scope, its
credential type, lifetime and acceptors; the guardrail, egress and
mediation policy; the identifiers of the keys under which memory and policy
stores are encrypted, including every wrapped copy; and a policy record
holding $\Hmax$, the issuance profile, the declared acceptor parameters of
Definition~\ref{def:horizon}, the mediated action classes and an optional
retire-by time. Binding the manifest to what actually runs requires runtime
attestation, which reaches some elements and not others. The enforcing
components (identity custodian, gateway, policy engine, key manager, trust
registry) are attested. The runtime and its configuration are attested when
the runtime executes in a measured environment and pinned otherwise. Model
identity is attested only when the weights are loaded in a measured
environment or the provider offers attested inference; for an ordinary
hosted API it is declared. In no case is model \emph{behaviour} attested: a
digest identifies weights, and identical weights behave differently under a
different prompt, context or tool result. For a tool server the deployer
runs locally the server identity is a pinned code digest; for a third-party
or remote server it is the endpoint identity with the server's own
attestation if it offers one, and otherwise the tool is recorded as an
\emph{unattested dependency}. The gateway presents to the model only tool
descriptions matching the approved digest, and a change suspends the tool
until re-approval. This closes one tool-poisoning channel, the mutation of a
description after approval~\cite{invariant2025toolpoisoning}; it does not
address a description that was malicious when approved, or malicious tool
\emph{outputs}, which are untrusted input at locus L1.
\begin{align}
\Phi_{\mathrm{dep}} \;\equiv\;& \mathrm{Bind}(E_{\mathrm{sel}}) \,\wedge\,
  \mathrm{Meas}(\mu) \,\wedge\, \mathrm{Conf}(\Mf, \Mf_{\mathrm{assessed}})
  \,\wedge\, S \subseteq S_{\mathrm{lp}} \nonumber\\
 &\wedge\; \forall t \in \Tools: \bigl(\mathrm{Pin}(t) \vee
  \mathrm{Unatt}(t)\bigr) \,\wedge\, |\{t : \mathrm{Unatt}(t)\}| \leq
  n_{\mathrm{un}} \,\wedge\, \mathrm{Dec}(\Mf). \label{eq:phidep}
\end{align}
$\mathrm{Bind}$ holds when the manifest commits to the root of a selection
artefact with the same model identity and configuration; $\mathrm{Meas}$
when the quote verifies and the enforcers' measurements equal their
reference values; $\mathrm{Conf}$ when the live manifest equals the assessed
one; and $\mathrm{Dec}$, the precondition for a bounded teardown, when every
scope has a finite lifetime or only acceptors that consult the issuer, $K$
enumerates all wrapped copies, and $\Hmax$ and the profile are set. The
evidence $E_{\mathrm{dep}}$ is logged at provisioning and re-attested at a
declared interval and on change events~\cite{openid2025caep}, each version
committing to its predecessor, so that drift is a logged event with latency
bounded by the interval. The previous version claimed ``decommissionability
by construction''. The accurate claim is narrower: because $\Mf$ enumerates
identity, bindings, scopes and store keys at provisioning, the inventory
that \textsc{Quiesce} needs exists from birth \emph{for manifest-declared,
custodian-mediated state}, and $\mathrm{Dec}(\Mf)$ makes the horizon of such
a deployment finite. Neither statement covers state created outside the
manifest, an unattested tool's downstream state, or plaintext that leaves
the custodial domain. \emph{Status: designed; the composition is unbuilt.}

\subsection{Phase III --- Proof-of-Operation}
\label{sec:poop}
Classical audit tests \emph{assertions} over a population of transactions,
and agentic operation admits the same structure over a population of agent
actions. The question is which population. Let $\mathcal{K}$ be the action
classes declared in the manifest and $\mathcal{K}_{\mathrm{med}} \subseteq
\mathcal{K}$ those whose effect requires a capability only a custodian
holds. We assume \textbf{A-Med}: no action of a class in
$\mathcal{K}_{\mathrm{med}}$ takes effect without traversing its custodian's
enforcement point. This is complete
mediation~\cite{saltzer1975protection} per action class, and it is an
assumption. The argument for it is architectural: the credential an effect
needs is injected at the gateway and never enters the runtime, and the
runtime's egress is restricted to the gateway. It fails where a tool has
egress of its own, a credential has leaked into the model's context, or a
side channel carries the effect. Coverage
$c_{\mathrm{med}} = |\mathcal{K}_{\mathrm{med}}|/|\mathcal{K}|$ is reported
with every artefact. The assertions the previous version called
``population-wide'' are population-wide over mediated actions and say
nothing about the rest; for reasoning steps no independent observer exists
and no completeness is claimed.

The aspect model is four hash-chained event streams segmented into audit
epochs: three \emph{custodian streams} (identity; tool gateway; memory and
trust), each recording the events its custodian mediates with the decision
taken, and the \emph{runtime stream}, the agent's own transcript committed
by the operator's runtime. Each mediated event names the actor chain and
carries the hash of the runtime record it implements; each stream's
per-epoch root is logged. For epoch $j$,
\begin{equation}
\label{eq:phiop}
\Phi_{\mathrm{op}}^{j} \;\equiv\; \mathrm{Att}^{j} \wedge
\mathrm{Auth}^{j} \wedge \mathrm{Rec}^{j} \wedge \mathrm{Int}^{j} \wedge
\mathrm{Tim}^{j} \wedge \mathrm{Exc}^{j}:
\end{equation}
every mediated event names the agent's pseudonym and epoch and was made
with a credential the identity custodian validated ($\mathrm{Att}$,
observed); every admitted event's scope lies within the manifest version
live at its time ($\mathrm{Auth}$, observed and recomputable); the fraction
of custodian events matched by a runtime record is at least $\omega_{\min}$
and no runtime record claims an external-effect action without a custodian
counterpart ($\mathrm{Rec}$; the fraction is $\omega$ of
Eq.~\eqref{eq:cgi}); each stream has one logged root per epoch, extending
the previous one ($\mathrm{Int}$); event times lie in the epoch window up
to $\delta$, epochs abut, and every high-consequence action has a decision
record that precedes its effect, taken at the gateway ($\mathrm{Tim}$); and
no finding at or above the declared severity is open ($\mathrm{Exc}$). An
epoch that fails a conjunct is logged as exceptioned. The summary
$E_{\mathrm{op}}^{j}$ carries the stream roots, the manifest root, its
predecessor's root, the epoch boundaries, $c_{\mathrm{med}}$ and the result
of each assertion over the full population of mediated
events~\cite{vasarhelyi1991continuous}, recomputable from the streams or
produced inside an attested assertion engine.

\paragraph{Attribution from action to input.} That an action was taken
\emph{by this identity} is observed by the custodian. That it was caused
\emph{by this input} is a different kind of claim, and under prompt
injection it cannot in general be read off a transcript: the output depends
on the whole context, and an injected instruction need not be the last or
the most salient item in it. We therefore do not attribute an action to a
single triggering input. Each runtime record carries a \emph{provenance
set}: the identifiers and trust labels of every content item in the model's
context when the action was emitted. The set over-approximates the cause.
It supports the statement ``this action was taken with untrusted item $u$ in
context'', which an investigation needs and a policy can act on. Its tag is
declared, since the operator's runtime records it; it becomes
enforcement-grade only where a trusted planner tracks information flow from
inputs to tool calls~\cite{debenedetti2025camel,costa2025fides} in a
measured environment. Under delegation the unit of attribution is the actor
chain. Where delegation uses token exchange, the custodian observes the
nested \texttt{act} claims of the presented token~\cite{rfc8693}. Where an
agent acts on another's request with its own credential, the custodian
observes only the acting agent, and such delegation can launder
attribution; the artefact marks those events.

\paragraph{GRC alignment.} Table~\ref{tab:grc} maps the artefacts to the
NIST AI RMF~\cite{nist2023airmf}, ISO/IEC~42001~\cite{iso42001} and the EU
AI Act~\cite{euaiact2024}. It says which requirement an artefact supplies
\emph{evidence relevant to}; it does not say that producing the artefact
satisfies the requirement, and it is not legal advice. Articles~12 and~14
bind high-risk systems, and many agent deployments are not high-risk within
the Act's classification. Under the amending regulation of
July~2026~\cite{euomnibus2026} the high-risk requirements apply from
2~December 2027 for the stand-alone systems of Annex~III and from 2~August
2028 for systems embedded in products under Annex~I. And Article~14
requires that natural persons can oversee the system effectively: a
pre-commit interception point is a technical hook for that oversight and
does not supply the people, authority or competence the Article
presupposes. \emph{Status: designed; detector quality and threshold
calibration are open research.}
\endgroup

\begin{table}[!htbp]
\caption{GRC mapping: requirements to which each artefact supplies relevant
evidence. Alignment is not compliance. Identifiers are those of NIST AI
RMF~1.0, ISO/IEC~42001:2023 and Regulation (EU) 2024/1689.}
\label{tab:grc}
\scriptsize
\setlength{\tabcolsep}{3pt}
\begin{tabular}{@{}L{0.14\columnwidth}L{0.23\columnwidth}L{0.19\columnwidth}L{0.22\columnwidth}L{0.15\columnwidth}@{}}
\toprule
\textbf{Artefact} & \textbf{NIST AI RMF 1.0} & \textbf{ISO/IEC 42001} &
\textbf{EU AI Act} & \textbf{Not supplied}\\
\midrule
$E_{\mathrm{sel}}$ &
MEASURE~2.3 (performance in deployment-like conditions); 2.7 (security and
resilience evaluated) &
A.6.2.4 (verification and validation) &
Art.~15: supporting evidence only &
validity of the evaluation\\
$E_{\mathrm{dep}}$ &
GOVERN~1.6 (inventory) &
A.6.2.5 (deployment); A.6.2.7 (technical documentation) &
Art.~12(1): logging capability by configuration &
attestation of model behaviour\\
$E_{\mathrm{op}}$ &
MEASURE~2.4; MANAGE~4.1 (monitoring in production) &
A.6.2.6 (operation and monitoring); A.6.2.8 (event logs) &
Art.~12(1)--(2); Arts.~19(1), 26(6): logs kept at least six months &
unmediated classes; reasoning steps\\
Pre-commit interception &
MANAGE~2.4 (supersede, disengage, deactivate) &
A.6.2.6 &
Art.~14(4)(a), (e): monitor; intervene or interrupt &
the human overseers\\
Exception record &
MANAGE~4.3 (incidents tracked) &
Clause~10.2 (nonconformity) &
Art.~26(5): deployer monitoring &
root-cause analysis\\
PoD, \textsc{Fail} &
GOVERN~1.7 (decommissioning) &
A.6 life cycle; no control specific to retirement &
none in Arts.~12, 14; log retention continues &
erasure in the legal sense\\
\bottomrule
\end{tabular}
\end{table}

\begingroup
\subsection{Composition: a conditional theorem and an assurance-case pattern}
\label{sec:composition}
Table~\ref{tab:phases} aligns the four phases. Their evidence composes as a
chain: a deployment attestation commits to the selection evidence it
deployed, each operation summary commits to the manifest version it was
judged against and to its predecessor, and the PoD commits to the last
operation summary. The previous version called the resulting argument a
composition theory and stated two obligations, O1 and O2, as conjectures.
The composition itself is routine, and we prove it. What it needs from each
link is not routine, and for three of the four links it is not established.
For an agent instance $(\mathit{pid}, \varepsilon)$ the chain and the
lifecycle predicate are
\begin{align}
\mathit{Ch} \;&=\; \bigl(E_{\mathrm{sel}},\;
E_{\mathrm{dep}}^{1},\dots,E_{\mathrm{dep}}^{m},\;
E_{\mathrm{op}}^{1},\dots,E_{\mathrm{op}}^{n},\;
\mathrm{PoD}\bigr), \nonumber\\
\Lambda(a,\varepsilon) \;&\equiv\; \Phi_{\mathrm{sel}} \wedge
\bigwedge\nolimits_{k} \Phi_{\mathrm{dep}}^{k} \wedge
\bigwedge\nolimits_{j} \Phi_{\mathrm{op}}^{j} \wedge \mathcal{C}(\sigma).
\label{eq:lambda}
\end{align}
The chain verifier \textsc{VerifyChain} (Supplement~S8) takes one set of
verification roots $\mathcal{R}$ and a fresh tree head and checks, with an
inclusion proof for every artefact: (V1)~each link with its own verifier;
(V2)~that the first manifest commits to the selection evidence and each
manifest version to its predecessor; (V3)~that each operation summary
commits to its predecessor, that consecutive epochs abut, and that each was
judged against the latest unrevoked manifest version logged before its
start; (V4)~that the first epoch starts at the provisioning record and the
earliest \textsc{Fenced} record is logged no earlier than the end of the
last; (V5)~that the PoD commits to the last summary and that no artefact was
revoked before its successor relied on it; and (V6)~that all artefacts name
the same $(\mathit{pid}, \varepsilon)$ and appear in the log in chain
order. It is \emph{prefix-monotone}: it returns the longest prefix that
verifies, so a missing link yields a bounded claim and not a silent
downgrade.

\begin{table}[!htbp]
\caption{The lifecycle at a glance. Each phase carries an aspect model, a
completeness predicate, an evidence {artefact} and a maturity label.
{ The ``weakest tag'' column gives the weakest trust basis among the
fields the predicate uses (Section~\ref{sec:framework}).}}
\label{tab:phases}
\footnotesize
\setlength{\tabcolsep}{4pt}
\begin{tabular}{@{}L{0.10\textwidth}L{0.195\textwidth}L{0.23\textwidth}L{0.17\textwidth}L{0.10\textwidth}L{0.10\textwidth}@{}}
\toprule
\textbf{Phase} & \textbf{Aspect model} & \textbf{Predicate} &
\textbf{Evidence} & { \textbf{Weakest tag}} & \textbf{Maturity}\\
\midrule
I Selection &
$(\mathsf{m},\mathsf{hn},B,\mathbf{s},\mathit{cfg},\mathcal{D})$ &
$\Phi_{\mathrm{sel}}$ (Eq.~\ref{eq:phisel}): provenance; attested run;
validity conditions; thresholds &
$E_{\mathrm{sel}}$: attested, logged evaluation record &
{ declared (validity conditions)} & designed\\
\addlinespace[2pt]
II Deployment &
manifest $\Mf$ &
$\Phi_{\mathrm{dep}}$ (Eq.~\ref{eq:phidep}): binding; measured enforcers;
conformance; least privilege; tool pinning; bounded-teardown precondition &
$E_{\mathrm{dep}}^{k}$: quoted manifest versions &
{ declared (hosted model identity; remote tools)} & designed\\
\addlinespace[2pt]
III Operation &
custodian and runtime streams over $\mathcal{K}_{\mathrm{med}}$ &
$\Phi_{\mathrm{op}}^{j}$ (Eq.~\ref{eq:phiop}): six assertions per epoch &
$E_{\mathrm{op}}^{j}$: per-epoch summary + exceptions &
{ declared (runtime stream; provenance sets)} & designed\\
\addlinespace[2pt]
IV Decommissioning &
$\sigma=(\dC,\dT,\dM,\dP,\dR)$ &
$\mathcal{C}(\sigma)$ (Eq.~\ref{eq:completeness}) and issuance rule &
PoD (Algs.~\ref{alg:coordinator}--\ref{alg:auditor}) &
{ attested; declared acceptor parameters} &
{ \textbf{formally analysed; simulated}}\\
\bottomrule
\end{tabular}
\end{table}

\begin{theorem}[Conditional composition; formerly O1]
\label{thm:comp}
Assume \emph{(C1) link soundness}: if a link's verifier accepts artefact $E$
under $\mathcal{R}$ then the link's predicate held for the identity, epoch
and window $E$ names; \emph{(C2)} the cryptographic assumptions;
\emph{(C3)} T1c, with the same roots for every link; \emph{(C4)} T2a and a
tree head no older than $\Dhead$. If \textsc{VerifyChain} accepts the whole
chain then, except with negligible probability, the chain has
\emph{identity continuity} (every artefact concerns the same instance);
\emph{configuration binding} (the selection evidence is the one deployed,
and every epoch was judged against the manifest version then live);
\emph{temporal ordering and contiguity} (no interval between provisioning
and fence lies outside an audited epoch); \emph{revocation} (no artefact
was revoked or superseded when its successor relied on it);
\emph{freshness} (the chain reflects the log up to a head at most $\Dhead$
old, with currency as in Lemma~\ref{lem:epoch}); and \emph{trust-anchor
consistency} (one set of roots); and consequently $\Lambda(a,\varepsilon)$
holds.
\end{theorem}
\begin{proof}[Proof sketch]
By (V1) and (C1) each link predicate held for what its artefact names; (V6)
gives identity continuity. Each artefact commits to the root of its
predecessor, which by collision resistance determines it uniquely; with
(V2) and (V3) this gives configuration binding. Log positions are totally
ordered under (C4), and (V3) and (V4) make the epochs partition the interval
from provisioning to fence. (V5) gives revocation, the tree-head check
freshness, and the single $\mathcal{R}$ consistency.
\end{proof}

\begin{corollary}[Chain non-forgeability; formerly O2]
\label{cor:nonforge}
With the operator's keys compromised, an adversary who causes
\textsc{VerifyChain} to accept a chain for which some link predicate is
false has violated (C1) for that link. For fields that are attested or
observed this requires forging a signature of a custodian enclave or a
quote, or finding a hash collision. For fields that are declared it
requires only that the declaring party state a falsehood.
\end{corollary}

The theorem and corollary are \st{proved}; their weight rests on (C1). For
the decommissioning link (C1) is Corollary~\ref{cor:g1} with
Theorem~\ref{thm:g2}. For the other three it is a design requirement on
verifiers that do not yet exist, and the corollary shows where it cannot be
met even in principle: wherever a predicate depends on a declared field,
soundness is bounded by the honesty of the declarer. The operator declares
the runtime stream and the provenance sets, the vendor the training
cut-off, a benchmark assessor validity. The chain can make such
declarations attributable, timestamped and inconsistent if changed. It
cannot make them true. We therefore present the lifecycle argument as an
assurance-case pattern~\cite{gsn2021standard}: a fixed structure of claims,
each with its evidence artefact and trust tag, in which the theorem
guarantees that the pieces fit together and the tags say how much each
piece is worth.

\paragraph{The socio-technical boundary.}\label{sec:socio}
Technical verifiability does not by itself produce assurance: a technical
and a social subsystem have to be optimised jointly~\cite{trist1951}, a
principle recast for AI by the intelligent sociotechnical-systems
framework~\cite{xu2024ists}. Evidence is not trust: explanation and trust
are only moderately correlated in AI systems~\cite{atf2026trust}, and the
weight a PoD carries before a regulator, an insurer or a court is an
institutional determination. Risk assessment by the deploying organisation
neglects the parties on whom failure falls~\cite{clarke2024stakeholder};
operator-independence hands those parties the ability to check, but the
verifier ecosystem it presumes is an institutional design problem, and a
minimum-diversity rule, at least $n_{\mathrm{mon}}$ monitors drawn from
distinct stakeholder classes, turns the honest-monitor assumption T2b into a
checkable configuration property. The guarantees of
Section~\ref{sec:anchor} govern the technical subsystem only.
\endgroup

\FloatBarrier
\begingroup
\section{Privacy Analysis}
\label{sec:privacy}

The framework creates records: custodian and runtime streams, evidence
artefacts, and entries in a log that is public by design and append-only by
construction. Records of what an agent did are records about the people it
acted for and about, and a design whose answer to every assurance question
is ``log it'' creates a privacy problem while solving a security one.
Everything in this section is \st{designed}: no leakage has been measured
and no data-protection impact assessment carried out.

\paragraph{Assets and adversaries.} The assets are the content of runtime
transcripts (prompts, retrieved documents, tool inputs and outputs, which
may hold personal data of users and of third parties); the agent's memory
and retrieval stores before \textsc{Erase}; identifiers of the agent, its
principals, relying parties and peers; structure (who delegates to whom,
which tools are used with which scopes); and behavioural metadata (when and
how much an agent acts, when it was provisioned and retired, how much
residue its teardown left). We consider six adversaries, each an intended or
unavoidable recipient of some artefact: \textbf{V1}, a curious auditor who
uses the access granted for one assertion to learn more; \textbf{V2}, a
reader of the public log; \textbf{V3}, a peer or relying party, who sees its
own interactions and the log; \textbf{V4}, a custodian insider, who sees one
dimension's stream; \textbf{V5}, an observer of traffic to the log and the
custodians; and \textbf{V6}, a later key holder, who obtains a key, a salt
or a broken primitive after the retention period.

\paragraph{Goals.} \textbf{P1 (log minimisation):} no log entry contains
personal data in the clear, encrypted, or as a plain or weakly salted hash;
entries hold signatures, measurements, policy parameters, pseudonyms,
counts, times and \emph{commitments} to off-log payloads.
\textbf{P2 (pseudonymity):} an agent appears in $\Log$ under
$\mathit{pid} = \mathrm{PRF}_{k_{\mathrm{dep}}}(\mathrm{id}(a))$ for a
per-deployment key, so V2 cannot link two deployments of one organisation;
principals, relying parties and peers appear only inside committed
payloads. \textbf{P3 (tiered, logged disclosure):} tier~0 is the public
log, tier~1 epoch summaries and evidence fields, tier~2 custodian streams,
tier~3 runtime transcripts; access above tier~0 needs a logged grant naming
the auditor, the assertion, the epochs and an expiry, an auditor verifies at
the lowest tier that suffices, and an attested assertion engine lets V1
check a population-wide result without tier~2 access.
\textbf{P4 (erasability):} every payload that may hold personal data is
stored off-log, encrypted under a per-object key and committed under a
per-object opening, so that destroying both leaves nothing on the log from
which it can be recovered or recognised. \textbf{P5 (bounded retention):}
every payload carries a deadline $t_{\mathrm{ret}}$ derived from the longest
duty that applies, at which its key and opening are destroyed.
\textbf{P6:} what P1--P5 do not hide is enumerated per artefact
(Table~\ref{tab:leak}).

\paragraph{Confidentiality of hash-chained streams, and metadata.} A hash
chain protects integrity and nothing else: if leaves are hashes of
low-entropy records (a tool name, a scope, a user identifier), V2 can
confirm guesses by recomputation, and a root over such leaves is a hash of
personal data. Each leaf is therefore a commitment to the event record
under a fresh opening; records and openings are kept off-log under per-epoch
keys held by the custodian, and only roots are logged. A salted hash is
hiding only computationally and stays linkable to the record while the salt
exists; a perfectly hiding commitment reveals nothing once the opening is
gone. The cost of commitments on high-volume streams has not been measured.
Three leaks are structural. A PoD reveals \emph{that} a pseudonymous agent
was retired and \emph{when}, which is its purpose; the cadence of operation
summaries reveals that an agent is active; and event counts are visible
because the reconciliation assertion needs them. A fixed anchoring cadence
removes fine-grained timing; bucketing counts or adding calibrated noise to
published aggregates would reduce volume leakage, and neither is evaluated
here. A custodian's long-lived evidence key links everything it signs,
which is intended; an agent-side attestation key must not be reused across
deployments, or it defeats P2.

\begin{table}[!htbp]
\caption{Residual leakage to a reader of the public log (tier~0), per
artefact, and the measure that limits it. Status: designed; not measured.}
\label{tab:leak}
\footnotesize
\setlength{\tabcolsep}{4pt}
\begin{tabular}{@{}L{0.14\textwidth}L{0.36\textwidth}L{0.42\textwidth}@{}}
\toprule
\textbf{Artefact} & \textbf{Visible at tier 0} & \textbf{Measure, and what
remains}\\
\midrule
$E_{\mathrm{sel}}$ & model identifier, harness digest, benchmark roots,
time & no personal data expected; metric values at tier~1 if commercially
sensitive. Remains: that a named model was evaluated.\\
\addlinespace[2pt]
$E_{\mathrm{dep}}$ & $\mathit{pid}$, epoch, manifest root, enforcer
measurements, $\Hmax$, profile, time & tool allowlist, scopes and acceptors
are committed, not listed. Remains: that a deployment exists, when it began
and changed, and its policy parameters.\\
\addlinespace[2pt]
$E_{\mathrm{op}}^{j}$ & $\mathit{pid}$, epoch boundaries, four roots,
coverage, event counts, exception count & commitments at the leaves; fixed
cadence; optional bucketing of counts. Remains: activity level per epoch
and the presence of exceptions.\\
\addlinespace[2pt]
$e_d$ and PoD & $\mathit{pid}$, epoch, inventory digest, residue size and
expiries, $H$, time & residue items are committed identifiers. Remains:
retirement time, how many items outlive clearance and until when.\\
\addlinespace[2pt]
\textsc{Fail} record & $\mathit{pid}$, epoch, failing dimension, reason &
none beyond pseudonymity. Remains: that a teardown failed and in which
dimension, which is information about the operator's security posture.\\
\addlinespace[2pt]
\textsc{Fenced}, provisioning and issuance records & $\mathit{pid}$,
epoch, dimension, time; under issuance transparency, one record per
issuance & batch issuance records per interval. Remains: epoch count and
lifetime; issuance volume under the detection profile.\\
\addlinespace[2pt]
Access grants (P3) & auditor identity, assertion, epochs, expiry & auditor
pseudonyms where the auditor's identity is itself sensitive. Remains: that
an audit took place.\\
\addlinespace[2pt]
Peer acknowledgements & none at tier~0 (inside committed evidence) &
disclosed at tier~2. Remains at tier~2: the peer and delegation graph.\\
\bottomrule
\end{tabular}
\end{table}

\paragraph{Append-only logs, erasure and retention.} Under the
GDPR~\cite{gdpr2016} personal data must be limited to what is necessary
(Article~5(1)(c)), kept in identifiable form no longer than necessary
(Article~5(1)(e)) and erased on request in the cases of Article~17(1),
unless an exemption of Article~17(3) applies, among them compliance with a
legal obligation. In the other direction, providers and deployers of a
high-risk AI system must keep its automatically generated logs for at least
six months (Articles~19(1) and~26(6) of the AI Act~\cite{euaiact2024}). Such
a duty justifies keeping a record for the required period, not for the
lifetime of a log. The European Data Protection Board's guidelines on
blockchain technologies~\cite{edpb2025blockchain}, final since July~2026,
address the same structure: they treat encrypted and hashed personal data on
a ledger as personal data, recommend keeping personal data off the ledger
with only a proof of existence on it, and do not treat deletion of a key or
salt as sufficient in general, since ciphertext is unintelligible only while
the algorithm holds and the key has not leaked. For commitments they go
further: where a perfectly hiding scheme is used and the original data and
opening are deleted, what remains can no longer be used to recover or
recognise the data. P1 and P4 follow that guidance. During the retention
period a payload is kept under P3 and an erasure request is answered under
the applicable exemption; at $t_{\mathrm{ret}}$, or earlier on a valid
request to which no exemption applies, its key and opening are destroyed.
The log's entries and proofs remain verifiable, and what is lost is the
ability to open the commitment. Technically this establishes cryptographic
inaccessibility under T1a for payloads that existed only under the destroyed
keys (T4). Whether it constitutes erasure in law, or renders the remainder
anonymous, depends on the commitment scheme, the competent authority's
assessment and the jurisdiction; we claim the technical property and leave
the legal characterisation to an impact assessment for the deployment. Two
tensions remain. PoD and \textsc{Fail} records are permanent, and are
personal data if $\mathit{pid}$ can be linked to a person, which P2 does not
prevent for an agent that acts for one identifiable individual. And erasing
an agent's memory at retirement may conflict with a retention duty over its
content: the manifest must classify stores by retention class, and
\textsc{Erase} for a store under a live duty transfers its key to a
retention custodian, to be destroyed at $t_{\mathrm{ret}}$; the evidence
then lists the store in its residue with $h_{\dM} = t_{\mathrm{ret}}$ and
the issuance rule applies. A deployment whose retention duties exceed
$\Hmax$ cannot both retain and certify, and the design makes that conflict
explicit. Until \textsc{Erase}, memory is exposed to poisoning and to
extraction through the agent's own outputs; the streams record every
mediated store access, but extraction inside a permitted output to a
permitted recipient is not detected by mediation.
\endgroup

\FloatBarrier
\section{Validation Plan}
\label{sec:roadmap}
{ The designs of Sections~\ref{sec:framework} and~\ref{sec:privacy} are
constructions and not evaluated systems. \emph{None of the studies below has
been run, and no result is reported for any of them.} The previous version
listed an ``expected outcome'' for each as a point value; those values had
no empirical basis and have been removed. Supplement~S9 gives the full
plan, with a design, a primary metric, an acceptance criterion and a
refutation criterion per study. \emph{Selection:} attested suite scores for
at least twelve deployed agents are compared with their audited exception
rates, and the design is refuted if the confidence interval of the rank
correlation contains zero; an adaptive attacker with a logged query budget
tests whether pass-rate inflation leaves a trace in the access log.
\emph{Deployment:} injected scope, guardrail and tool-description changes
test whether drift is detected within the re-attestation interval and
whether a description mutated after approval ever reaches the model.
\emph{Operation:} a red-team search for unmediated paths attacks A-Med
directly; omissions injected into the runtime stream must all be exposed by
reconciliation; an authorisation-bypass rate above one percent refutes the
design. \emph{Anchor phase:} fault injection must end, in every run, in a
\textsc{Fail} record; a field measurement replaces the assumed inputs of the
simulation with measured distributions, including the delay between
acknowledging and enforcing a revocation; and custodian-key reveal and
epoch currency are to be treated in Tamarin and the supplementary module
composed with the inherited specification. \emph{Composition and privacy:}
premise (C1) is to be discharged for the attested and observed fields of
the three designed links, a chain checker tested on lifecycles with injected
gaps, and linkage attacks run on tier-0 data from a synthetic deployment.}

\FloatBarrier
\begingroup
\section{Limits and Threats to Validity}
\label{sec:limits}\label{sec:threats}
The framework does not establish that an agent is secure. It supports
specific, phase-scoped claims under stated assumptions, and the following
are outside them.
\begin{enumerate}[leftmargin=1.6em,itemsep=0pt,topsep=2pt]
  \item \textbf{State outside the custodial domain.} A PoD does not reach
  state duplicated before the fence, plaintext outside the encryption
  discipline, influence the agent's memory has already exerted, or shared
  base weights.
  \item \textbf{Items outside the registries.} Without either profile, a
  credential, binding or grant minted outside the custodians and accepted
  by a relying party is invisible to the protocol; under the detection
  profile it is detected, not prevented.
  \item \textbf{Enforcement at acceptors.} An acknowledgement witnesses
  receipt of a revocation, not its enforcement, and the horizon is a bound
  only if the declared acceptor parameters are true.
  \item \textbf{A compromised custodian enclave} can obtain a PoD for an
  uncleared dimension, and nothing in the certificate reveals it.
  \item \textbf{Physical attacks on TEEs.} Against an adversary with
  physical access to custodian or coordinator hosts the certificate proves
  nothing.
  \item \textbf{An operator who never starts a teardown} produces no
  record, unless a retire-by time was logged in advance.
  \item \textbf{Model behaviour.} Attestation identifies code,
  configuration and, sometimes, weights; it never certifies how a model
  will behave.
  \item \textbf{Unmediated actions and declared fields.} Operation-phase
  assertions cover mediated action classes only, attribution to an input
  is an over-approximation recorded by the operator, and wherever a
  predicate uses a declared field the chain makes the declaration
  attributable, not true.
  \item \textbf{Formal coverage.} The inherited models, which we have not
  re-run and rely on as described in~\cite{ghanem2026epitaph}, do not
  represent the fence, the retry budget, the horizon or the epoch check;
  the supplementary module that does is a small standalone abstraction
  written by the authors of the theorems it checks; and the new theorems
  are proof sketches, which can hide errors a mechanised proof would expose.
  \item \textbf{Performance figures} are simulated under assumed inputs
  for $\Hmax = 0$, or measured on a single host; they are inherited and
  have not been independently reproduced, and their intervals quantify
  Monte-Carlo error only.
  \item \textbf{The earlier phases} are designed only: no prototype or
  case-study result exists, the composition theorem is conditional on a
  premise established for one link of four, and the index of
  Eq.~\eqref{eq:cgi} is unvalidated.
  \item \textbf{Compliance.} Alignment with the NIST AI RMF,
  ISO/IEC~42001 or the EU AI Act is not conformity with them, and whether
  cryptographic erasure satisfies a legal duty of erasure is a legal
  question the article does not answer.
\end{enumerate}
\endgroup

\FloatBarrier
\section{Conclusion}
\label{sec:conclusion}
{ An agent that has been switched off can still hold capability: in
tokens that have not expired, in keys that were copied, in grants a peer
still honours. We have shown that the retirement of such an agent can be
given a certificate that a third party can check without trusting the
operator, and have stated what that certificate rests on and how far it
reaches. The Proof-of-Decommissioning is issued only on custodian-attested
evidence for every state dimension and only when the residual capability is
bounded by a finite, policy-acceptable horizon; it is sound per dimension
under attestation and custodian-separation assumptions that we enumerate
and assess; a single compromised custodian enclave defeats it for that
custodian's dimension and no other; and a teardown that cannot be completed
ends in a logged failure. These properties are formally analysed under
stated trust anchors, with machine-checked support that is inherited for the
core protocol and new, on a small scale, for the refinements; they are not
a proof about a deployed system. For selection, deployment and operation we
have given predicates, evidence formats and verifiers, and a theorem under
which the four artefacts compose, as designs whose central premise is open.
The privacy analysis shows that the records the framework creates can be
kept off a public log and made erasable, at a cost not yet measured and
with a legal status that depends on choices the deployer must make. Whether
an agent is secure remains a larger question than any of these claims
answers.}

\section*{Data-Availability Statement}
The supplementary \tlaplus{} module \textsc{EpitaphExt}, its
model-checking configurations, the complete TLC output of every run
reported in Section~\ref{sec:formal}, the TLC build that produced it, a
script that repeats these runs and compares the results with those
reported, the evidence schemas of the designed phases in CDDL, and the
supplement are openly available at Zenodo~\cite{chachua2026artefact}
(\url{https://doi.org/10.5281/zenodo.25115994}). The code is released
under the MIT licence, and the data and documentation under CC~BY~4.0.
\bibliographystyle{ACM-Reference-Format}
\bibliography{references}

\end{document}


\title{Supplementary Material: A Lifecycle Assurance Framework for Agentic Software with a Formally Analysed Decommissioning Phase}

\renewcommand{\shortauthors}{Chachua et al.}
\maketitle

\noindent This supplement holds material moved out of the article to meet
its length limit: notation, full versions of tables that the article gives
in compact form, the methodology of the inherited simulation, the evidence
schemas and verifiers of the designed phases, the validation plan, and the
supplementary \tlaplus{} module. Section, table, figure, equation and
algorithm numbers with the prefix S refer to this supplement; all other
numbers refer to the article. The epistemic labels are those of the
article's Table~1.

\section{Notation and Renamings}
\label{app:notation}
Tables~\ref{tab:notation} and~\ref{tab:notation2} list the symbols used in
the article. Symbols
marked $\dagger$ were renamed in this revision to remove a collision; the
former symbol is given.

\begin{table}[!htbp]
\caption{Notation: system, protocol and guarantees. $\dagger$: renamed in
this revision.}
\label{tab:notation}
\footnotesize
\setlength{\tabcolsep}{4pt}
\begin{tabular}{@{}L{0.20\textwidth}L{0.42\textwidth}L{0.30\textwidth}@{}}
\toprule
\textbf{Symbol} & \textbf{Meaning} & \textbf{Formerly; collision removed}\\
\midrule
$\Sigma$, $\mathcal{A}$, $\mathit{Or}$, $\mathcal{U}$, $u_d$,
$\mathcal{V}$, $\mathsf{TEE}$ & deployment; agents; orchestrator;
custodians; custodian of dimension $d$; auditors; TEE & unchanged\\
$\Log^{\dagger}$ & transparency log & $\mathsf{L}$; collided with loci
L1--L6 and levels L0--L4\\
L1--L6 & attack-surface loci & unchanged\\
S0--S4$^{\dagger}$, $\ell$ & maturity levels; level index
$\ell \in \{0,\dots,4\}$ & L0--L4\\
$\varepsilon$ & lifecycle epoch of $\mathrm{id}(a)$ & unchanged\\
$\Adv^{\dagger}$, $\OpC{}^{\dagger}$ & network adversary; compromised
operator & $\mathcal{A}_{\mathrm{net}}$, $\mathcal{O}^{*}$; collided with
$\mathcal{A}$ and O1--O2\\
$\dC,\dT,\dM,\dP,\dR^{\dagger}$; $d$ & state dimensions (credentials,
tool bindings, memory, policy, trust); dimension index & $C,T,M,P,R$;
collided with CGI factors, T1--T5, the manifest\\
$\sigma(a)$, $\rho(a,t)$, $\rho_d$ & disposable state; residual attack
surface; enumerated residue of dimension $d$ & unchanged\\
$I_d(a)$, $I(a)$ & fenced inventory of dimension $d$; their union &
unchanged\\
$\clr_d$, $\mathcal{C}(\sigma)$, $e_d$ & clearance predicate; completeness
predicate; evidence & unchanged\\
$\Hash^{\dagger}$ & hash function & $\mathrm{H}$; collided with $H(a)$\\
$\mathrm{exp}(x)$, $P_x$, $\teff_p(x)$, $\theta_p$,
$\mathrm{acc}_p(x)$ &
expiry of item $x$; its honest acceptors; time from which acceptor $p$
consults the cleared state; $p$'s cache or enforcement delay; latest time
$p$ accepts $x$ & new\\
$h(x)$, $h_d$, $H(a)$, $W(a)$ & horizon of an item, a dimension, the
agent; residual window & $h_d$, $H(a)$ redefined as reference times\\
$\tclr_d$, $\tPoD$, $t_X$ & clearance time; log time of the PoD; log time
of record $X$ & $\tau_d$ in the evidence tuple\\
$t^{\mathrm{c}}_d{}^{\dagger}$, RTC & simulated containment time of
dimension $d$; $\max_d t^{\mathrm{c}}_d$ & $c_d$; collided with
credentials\\
$\Hmax$, $\mathit{prof}$ & policy bound on $W(a)$; issuance profile & new\\
$\delta$, $\Dmon$, $\Dhead$, $\Drsp$ & clock-skew bound; monitor detection
latency; head-freshness bound; response bound & $\Dmon$, $\Dhead$,
$\Drsp$ new\\
$\kr^{\dagger}$, $n_{\mathrm{mon}}{}^{\dagger}$ & retry budget; minimum
number of monitors & both $k$\\
$T_{\mathrm{call}}$, $T_{\mathrm{bo}}$, $T_{\mathrm{q}}$,
$T_{\mathrm{app}}$, $T_{\max}$ & call time-out; back-off; quote and append bounds; teardown
bound & new\\
$\mu_{\mathrm{coord}}$, $\mu_d$; $\mathsf{sk}_d$, $\mathsf{pk}_d$; $q$, $r$,
$\pi$, $\tau$ & reference measurements; evidence keys; quote, Merkle root,
inclusion proof, coordinator timestamp & unchanged\\
T1a, T1b, T1c, T2a, T2b, T3, T4, T5$_d$ & trust anchors, split & T1--T5\\
G1$_d$, G1--G6 & security goals & G1--G5\\
A1--A8 & attack classes & unchanged\\
\bottomrule
\end{tabular}
\end{table}

\begin{table}[!htbp]
\caption{Notation, continued: the index, the designed phases and the
privacy analysis. $\dagger$: renamed in this revision.}
\label{tab:notation2}
\footnotesize
\setlength{\tabcolsep}{4pt}
\begin{tabular}{@{}L{0.20\textwidth}L{0.42\textwidth}L{0.30\textwidth}@{}}
\toprule
\textbf{Symbol} & \textbf{Meaning} & \textbf{Formerly; collision removed}\\
\midrule
$v, p, \kappa, \omega^{\dagger}$; $\hat{v}, \hat{p}, \hat{\kappa}$ &
factors of Eq.~(1); normalised factors & $D, A, C, O$; collided
with dimensions, attacks, obligations\\
$w_d$, $P_{\mathrm{res}}(t)$ & exploitability weight; residual-access
probability & unchanged\\
$\mathsf{m}$, $\mathsf{hn}^{\dagger}$, $B$, $\mathbf{s}^{\dagger}$,
$\mathit{cfg}$, $\mathcal{D}$, $\Theta$ & model identity; harness digest;
benchmarks; score vector; configuration; duty class; thresholds &
$\mathsf{h}$ (collided with $h_d$); $\mathsf{v}$ (collided with $v$)\\
$\Mf^{\dagger}$, $\Tools{}^{\dagger}$, $S$, $g$, $K$, $\mathit{pol}$ &
manifest; tool allowlist; scopes; guardrail and egress policy; key
identifiers; policy record & $\mathsf{M}$, $\mathsf{T}^{*}$\\
$\mathcal{K}$, $\mathcal{K}_{\mathrm{med}}$, $c_{\mathrm{med}}$ & action
classes; mediated classes; mediation coverage & new\\
$\Phi_{\mathrm{sel}}$, $\Phi_{\mathrm{dep}}$, $\Phi_{\mathrm{op}}^{j}$,
$\Lambda$; $E_{\mathrm{sel}}$, $E_{\mathrm{dep}}^{k}$, $E_{\mathrm{op}}^{j}$ &
phase predicates; lifecycle predicate; evidence artefacts & unchanged\\
$\mathit{pid}$, $k_{\mathrm{dep}}$, $t_{\mathrm{ret}}$ & log pseudonym;
per-deployment key; retention deadline & new\\
$r_s{}^{\dagger}$ & Spearman rank correlation & $\rho$; collided with
residual attack surface\\
\bottomrule
\end{tabular}
\end{table}

\FloatBarrier
\section{Single-Component Compromise: Full Table}
\label{sec:suppcompromise}
Table~\ref{tab:compromise} is the full version of the article's
Table~3: it separates the log from its monitors and
the clock from declared parameters, and adds what an honest party can
detect and the available mitigation.

\begin{table}[!htbp]
\caption{Consequences of a single compromised or failed component, all other
assumptions holding (\emph{proved}, sketches). ``Honest dims'': dimensions
whose custodian enclave is intact. $\ast$: \emph{proposed}, not evaluated.}
\label{tab:compromise}
\scriptsize
\setlength{\tabcolsep}{3pt}\renewcommand{\arraystretch}{0.92}
\begin{tabular}{@{}L{0.135\textwidth}L{0.095\textwidth}L{0.24\textwidth}L{0.135\textwidth}L{0.18\textwidth}L{0.135\textwidth}@{}}
\toprule
\textbf{Component} & \textbf{PoD issued?} & \textbf{Goals} &
\textbf{Residual horizon} & \textbf{Detectable, by whom} &
\textbf{Mitigation}\\
\midrule
Operator, orchestrator, coordinator host, operator keys &
only with five valid $e_d$ &
G1--G5 hold. G6 holds if the coordinator runs; if it is withheld there is
no terminal record &
$H(a)$ if certified &
monitor: fence without terminal record after $T_{\max}$; unfenced epoch
after retire-by &
logged retire-by time; independent trigger$^{\ast}$\\
Custodian process or administrator $u_j$ (enclave intact) &
no, if it withholds: \textsc{Fail} &
all safety goals hold; G4 fails for this teardown; G6 holds &
none certified &
\textsc{Fail}$\langle j, \textsc{Stalled}\rangle$ (anyone) &
escalation; retry later\\
Custodian enclave $u_j$ (T3 or T1b for $\mu_j$) &
yes, with forged $e_j$ &
G1$_j$, G2 for $j$ and G1 fail; G1$_d$, G2 hold for honest dims; validity
(G3) no longer implies $\clr_j$ &
$j \in \{\dM,\dP\}$: unbounded. $j \in \{\dC,\dT,\dR\}$: existing items to
expiry; new issuance unbounded &
forged clearance: no. Post-fence issuance: monitor within $\Dmon$
(detection profile) &
revoke $\mu_j$ at acceptors; threshold custodians$^{\ast}$\\
T1a: a key copy left the boundary before \textsc{Erase} &
yes &
G2 fails for $\dM$, $\dP$; G1 holds formally but is void for them; $\dC$,
$\dT$, $\dR$ unaffected &
unbounded for $\dM$, $\dP$ &
no &
media sanitisation~\cite{nist2025sp80088r2}; key rotation\\
T1b platform-wide: attestation keys extractable &
yes, forgeable &
G1, G3 fail: evidence is the adversary's statement; clearance actually
executed remains in effect &
not established by the certificate &
no (platform revocation notices, out of band) &
physical access control; vendor diversity$^{\ast}$\\
T1c: wrong roots or reference values at an auditor &
yes &
G1, G3 fail for that auditor only &
as that auditor wrongly believes &
comparison with other auditors; logged reference values &
publish $\mu$ in $\Log$\\
T2a: log not append-only &
yes &
G5, currency and fence visibility fail; G1 holds; G2 holds under the
prevention profile &
$H(a)$ for inventoried items &
honest monitor, by consistency proofs (T2b) &
several logs; gossip$^{\ast}$\\
T2b: no honest monitor &
yes &
G1, G3 hold; G2 holds under the prevention profile; the detection profile
and overdue-teardown detection are lost &
$H(a)$; unlogged-rule violations unbounded &
no &
monitor diversity rule (Section~5.4)\\
T5$_d$: items outside the registry are accepted &
yes &
G1$_d$ holds over $I_d(a)$ only; G2 fails for the unenumerated items &
their expiry, or unbounded &
detection profile: monitor within $\Dmon$; otherwise no &
prevention profile\\
T4: plaintext copy outside the encryption discipline &
yes &
G2 fails for that copy &
unbounded &
not at teardown; egress evidence in operation (Section~5.3) &
egress mediation\\
Clock of an acceptor off by more than $\delta$ &
yes &
G2 bound shifts by the excess at that acceptor &
$H(a)$ plus the excess &
not by the protocol &
authenticated time\\
Declared parameters false (acknowledged but not enforced) &
yes &
G2 bound falls back to item expiry for the affected items &
up to $\mathrm{exp}(x)+\delta$ &
only by testing the acceptor~\cite{liu2026revocation} &
conservative setting: treat acceptors as local validators\\
Byzantine acceptor (relying party or peer) &
yes &
goals hold (stated for honest acceptors); that party may honour retired
items &
none at that party &
attributable where its acts are logged or signed &
expiry caveats; exclusion\\
\bottomrule
\end{tabular}
\end{table}

\FloatBarrier
\section{The Inherited Models in Detail}
\label{sec:suppinherited}
This section reproduces the description of the models
of~\cite{ghanem2026epitaph} and the argument for the sufficiency of bounded
checking. The results are \st{machine-checked} in that work and were not
re-run for the article.

In the \tlaplus{} model, each custodian progresses through
$\mathsf{live} \rightarrow \mathsf{severed} \rightarrow \mathsf{erased}
\rightarrow \mathsf{attested}$ over lossy, reordering channels; the coordinator
issues a PoD only when all custodians are attested. TLC verified the key
invariants over all reachable states for configurations up to three custodians
with bounded channels: \textsc{NoFalsePoD} (if a PoD exists, every custodian is
attested, hence $\mathcal{C}(\sigma)$ held---G1) and \textsc{NoResidualAccess}
(if a PoD exists, no dimension retains a live capability as the model
defines one, an item its custodian has not cleared---G2), with liveness
\textsc{EventualContainment} (under weak fairness on custodian actions and
message delivery, a PoD is eventually issued---G4) and no deadlock. A
\textsf{ByzantinePeer} refinement, under which acknowledgement never fires and
the trust dimension clears only by expiry, re-verifies all three properties: a
withholding peer can delay certification but can neither block it nor induce a
false one.

\paragraph{Why bounded checking suffices for the inherited properties.} TLC's
exhaustiveness is over
\emph{bounded} configurations, so the scope must be argued, on three grounds.
First, the small-scope hypothesis---that a high proportion of design defects
manifest already in small instances---is the working assumption of
model-finding practice and is well supported empirically for protocol-style
state machines~\cite{jackson2006}. Second, and specifically to this design, the
coordinator is \emph{structurally symmetric and data-independent} in the
custodian set: custodians are interchangeable up to their dimension label, and
the coordinator's only cross-custodian operation is the conjunction over
\textsf{attested} flags (the completeness gate), so the qualitatively distinct
control situations---no custodian attested, some but not all, all-but-one with
escalation, all attested, and each interleaved with loss, reordering, and
Byzantine withholding---are all exercised at three custodians; additional
custodians add conjuncts, not new interleaving classes. Third, the properties
whose difficulty genuinely grows without bound---unbounded adversarial
message derivation, replay across epochs, operator-key compromise---are
deliberately \emph{not} claimed from TLC at all but discharged in Tamarin's
unbounded symbolic setting: a division of labour in which the model checker
covers finite concurrency and the prover covers the unbounded adversary, in
the industrial tradition of using each tool for the regime it is sound
in~\cite{newcombe2015aws,meier2013tamarin}. { This is an argument and
not a proof; no cut-off theorem is claimed.}

In Tamarin, three lemmas formalise the cryptographic goals:
\textsc{PoD\_sound} (whenever an auditor accepts a PoD, each custodian executed
erasure for that agent-epoch---injective agreement { in Lowe's
sense~\cite{lowe1997hierarchy}}---even under the revealed
operator key, because evidence is TEE-signed and thus unforgeable { in
the model}; G1),
\textsc{Post\_revoke\_secret} (after a decommission event the adversary cannot
derive a valid capability secret; G2), and \textsc{No\_resurrect} (no trace
exists in which the adversary presents an accepted capability after a PoD for the
same epoch, acceptance being an event of an honest party that consults
the custodian's current state; a relying party that validates a
self-contained token locally performs no such consultation and lies outside
the model, which is the residue $h_{\dC}$ bounds, not a
protocol property). To be explicit about where Byzantine behaviour lives: it is
modelled in \emph{both} formalisms, by design differently. The
\tlaplus{} model carries it as the \textsf{ByzantinePeer}
refinement above (acknowledgement never fires; the trust dimension clears only
by expiry); the Tamarin model additionally admits a \emph{peer-key-compromise}
rule for the \texttt{R} dimension, under which \textsc{PoD\_sound} is insensitive
(acknowledgements enter the PoD only through custodian evidence signed under
TEE keys that rule does not reveal) and \textsc{No\_resurrect} holds
for \texttt{C}, \texttt{T}, \texttt{M}, \texttt{P} within the model's
acceptance semantics and, for \texttt{R}, up to
the grant-expiry bound when a
peer \emph{falsely} acknowledges while covertly retaining the edge---the false
acknowledgement being itself a signed, logged artifact that convicts the peer
post hoc (rows A5 and A8 of Table~7). The machine-checked
non-resurrection claim for \texttt{R} is thus the
expiry-bounded one by construction, sound at certificate time irrespective of
acknowledgement honesty; neither the model nor the certificate asserts
instantaneous edge deletion at a party outside the trust base. A
prevention-grade profile in which peers run TEE-attested edge custodians,
upgrading the bound to attested deletion, is a natural extension left to
future work.

\FloatBarrier
\section{Model Fidelity: Full Table}
\label{sec:suppfidelity}
Table~\ref{tab:fidelity} is the row-by-row version of the article's
Table~5.

\begin{table}[!htbp]
\caption{Model fidelity. \emph{ax}: assumed in the model (the property is
built into the model's rules or state space); \emph{chk}: violated in the
model unless the protocol prevents it, and checked; ---: not represented.
The last column lists what no model covers; ``inh.'' marks the models
inherited from~\cite{ghanem2026epitaph}; the supplementary module is
\textsc{EpitaphExt}.}
\label{tab:fidelity}
\footnotesize
\setlength{\tabcolsep}{4pt}
\begin{tabular}{@{}L{0.20\textwidth}L{0.10\textwidth}L{0.11\textwidth}L{0.10\textwidth}L{0.15\textwidth}L{0.235\textwidth}@{}}
\toprule
\textbf{Assumption or mechanism} & \textbf{\tlaplus{}} (inh.) &
\textbf{Tamarin} (inh.) & \textbf{Suppl.\ module} &
\textbf{Pen-and-paper (this article)} & \textbf{Outside every model}\\
\midrule
T1a key protection & ax & ax & ax & Thm.~4.7 uses it & key
extraction by side channel or interposer\\
T1b attestation unforgeability & --- & ax & ax & Thm.~4.2 uses it &
attestation-key extraction; forged quotes\\
T1c verification roots & --- & ax & --- & stated & wrong reference values at
an auditor\\
T2a append-only log & ax & ax & ax & Lem.~4.6 uses it & log
equivocation; split views\\
T2b honest monitor & --- & --- & --- & Thm.~4.7 (detection
profile) & monitor absence or capture; $\Dmon$\\
T3: operator cannot forge evidence & ax & chk (operator-key reveal) & ax &
Thm.~4.2 & ---\\
T3: custodian enclave compromise & --- & --- & chk (one forging custodian) &
Thm.~4.5 & threshold or replicated custodians\\
T4 encryption discipline & ax & ax & ax & stated & plaintext copies;
host snapshots\\
T5 inventory completeness & ax & ax & ax (closed item universe) &
Section~4.3 & out-of-registry issuance; both profiles\\
Clock skew $\delta$; cache $\theta_p$ & --- & --- & --- (set to 0) &
Def.~4.1 & skew beyond $\delta$; false declarations\\
Self-contained tokens; receipt versus enforcement & --- & --- (outside
acceptance rule) & chk (locally validated items) & Def.~4.1 &
acceptors that acknowledge and do not enforce\\
Fence and fenced inventory & --- & --- & chk & Lem.~4.4 & ---\\
Retry budget; \textsc{Fail} path; stalled custodian & --- & --- & chk &
Thm.~4.8 & timing bound $T_{\max}$\\
Horizon field and issuance gate & --- & --- & chk (no waiting) &
Section~4.3 & waiting loop of Alg.~1\\
Epoch currency; re-provisioning & --- & replay across epochs (chk) & --- &
Lem.~4.6 & absence proofs; verifiable index\\
Byzantine peer & chk (withholding) & chk (peer-key reveal) & --- &
Thm.~4.7 & Byzantine relying parties\\
Message loss and reordering & chk & chk (Dolev--Yao) & --- & --- & ---\\
\bottomrule
\end{tabular}
\end{table}

\FloatBarrier
\section{Simulation Methodology, Detailed Results and Sensitivity}
\label{sec:method}
Everything in this section is inherited from~\cite{ghanem2026epitaph} and
reported unchanged; the simulation was not re-run for the article, and it
is not security evidence.

The quantitative evaluation is a discrete-event simulation of a multi-agent
deployment, designed so that every headline number is reproducible, interval-
estimated, and stress-tested. Four decommissioning strategies are compared on the
residual attack surface they leave behind: \emph{naive delete}
(application-layer deletes only), \emph{revocation-only} (push revocation of the
identity and tool planes, dimensions \texttt{C}, \texttt{T}), \emph{unlearning-only}
(parametric and
memory forgetting in the machine-unlearning
tradition~\cite{cao2015unlearning,bourtoule2021sisa}, dimensions \texttt{M},
\texttt{P}), and
EPITAPH (all five dimensions, completeness-gated).

\paragraph{Design.} The experiment runs $50{,}000$ heterogeneous agent
retirements with a fixed seed. Agents are heterogeneous: each holds a variable
number of credentials, tool bindings, memory partitions, policy artifacts, and
trust edges drawn from count distributions, and a dimension is contained only
once its slowest item is. \emph{Concurrency is modelled explicitly rather than
averaged away}: within a retirement, the five custodians proceed as independent
concurrent event streams on a shared virtual clock---each credential's
revocation push is its own event chain with per-relying-party delivery,
acknowledgement, and exponential-backoff retry timers; each peer
acknowledgement, key-destruction, and tombstone is a separate event; and
failures reschedule only their own chain. Dimension containment $t^{\mathrm{c}}_d$ is the
completion time of the slowest item in dimension $d$, and the dimensions couple
only at the completeness join, $\mathrm{RTC} = \max_d t^{\mathrm{c}}_d$---so the simulation
reproduces exactly the weakest-link structure the protocol has, including races
in which one dimension's laggard (an unreachable relying party draining a TTL)
dominates an otherwise-fast teardown. Trials are independent, each drawing its
event streams from per-trial substreams of the master seed; the four strategy
arms are evaluated under \emph{common random numbers}, so paired comparisons
difference out simulation noise rather than absorbing it. Revocation and push operations are retried with
backoff and fail at realistic rates; a fraction of relying parties and peers is
unreachable within the observation horizon, so containment is never assumed
perfect. {Latency parameters} are not invented: they are taken from
the documented defaults of the underlying systems
(Table~\ref{tab:simparams})---workload-identity SVID lifetimes, RFC~7009
server-side revocation, Shared-Signals event delivery, unlearning compute costs
from the unlearning literature, and standard Ed25519 signature
costs~\cite{bernstein2012ed25519}. {The failure and reachability rates
(push-attempt failure, unreachable relying parties, offline and persistently
unreachable peers) and the TEE-quote and log-append latencies have no
documented default and are stated assumptions, as are the per-agent
credential, binding, and trust-edge count distributions, for which no public
measurement exists; all are examined in the sensitivity analysis}
(Section~\ref{sec:sensitivity}); the released code re-runs the study under any
alternative.

\begin{table}[!htbp]
\caption{Simulation parameters and their sources (times in seconds unless
stated). {Latency parameters are taken from documented system defaults;
failure and reachability rates, the quote and append latencies, and the count
distributions are stated assumptions} examined in
Section~\ref{sec:sensitivity}.}
\label{tab:simparams}
\small
\begin{tabular}{@{}lll@{}}
\toprule
\textbf{Parameter} & \textbf{Value} & \textbf{Source / rationale}\\
\midrule
Workload SVID TTL (JWT / X.509) & 300 / 3600 & SPIFFE/SPIRE defaults~\cite{cncf2024spiffe}\\
OAuth refresh-token revocation & immediate & RFC 7009 server-side~\cite{lodderstedt2013rfc7009}\\
Session-revoked push (per attempt) & 3.0 & delivered over Shared Signals~\cite{openid2025caep}\\
Push attempt failure & 3\% & retried with backoff\\
Relying party unreachable & 1\% & falls back to TTL drain\\
A2A peer offline & 1.2\% & 16\% of these stay unreachable\\
Unlearning compute & 20--180 & SISA/RU/SBU literature~\cite{bourtoule2021sisa}\\
Store compaction / backup lag & 1--24 h & tombstone reclaim window\\
Cryptographic erasure (key destroy) & 0.4--0.8 & logical containment~\cite{cachin2013deletion}\\
Ed25519 sign / verify & 0.05 / 0.11 ms & standard curve cost~\cite{bernstein2012ed25519}\\
TEE quote / log append & 3.6 / 27 ms & typical service latency\\
\bottomrule
\end{tabular}
\end{table}

\paragraph{Metrics.} Two primary metrics are reported. The
\emph{revocation time-to-containment} for a single retirement is
$\mathrm{RTC} = \max_d t^{\mathrm{c}}_d$, where $t^{\mathrm{c}}_d$ is the containment time of dimension
$d$---the ``zombie window'' generalised across dimensions. The
\emph{residual-access probability} $P_{\mathrm{res}}(t)$ is the probability that
at time $t$ an adversary retains a usable capability,
\begin{equation}
\label{eq:pres}
P_{\mathrm{res}}(t) \;=\; 1 - \prod_{d}\bigl(1 - w_d\,\mathbf{1}[\,t < t^{\mathrm{c}}_d\,]\bigr),
\end{equation}
where $w_d$ is a per-agent exploitability weight for an open dimension (live
credentials most severe, policy state least), drawn to correlate across the
dimensions of a given agent.

\begingroup
\paragraph{Stochastic inputs.} A trial draws: the number of credentials,
bindings, memory partitions, policy artefacts and trust edges of the agent;
for each push, success or failure of each attempt and its delivery delay;
for each relying party and peer, whether it is reachable; token lifetimes;
unlearning, compaction and key-destruction durations; the quote and append
latencies; and the exploitability weights $w_d$. Table~\ref{tab:simparams}
gives the values. The latency parameters come from documented system
defaults. The failure and reachability rates, the quote and append
latencies, the count distributions and the weights have no documented
source and are assumptions; the sensitivity study of
Section~\ref{sec:sensitivity} perturbs them.

\paragraph{Statistics, and why the bootstrap.} Trials are independent and
identically distributed given the master seed, and the reported statistics
are quantiles of RTC and proportions, for which no convenient parametric
form is available: the RTC distribution is a mixture of a fast mode and a
tail set by token lifetimes. The nonparametric percentile
bootstrap~\cite{efron1993bootstrap} is the standard interval estimator in
that situation, and every headline figure carries a $95\%$ interval from
$1{,}000$ resamples ($300$ for curve bands). Its limits should be read with
the figures. For the median and the p95 it is reliable at
$N = 50{,}000$. The p99 rests on the 500 slowest trials and its interval is
less stable. The post-declaration resurrection proportion of $0.01\%$
corresponds to about five events in $50{,}000$ trials; for so few events the
percentile bootstrap is known to be poor, the lower limit of zero is an
artefact of it, and an exact binomial interval would be the appropriate
report. Convergence was checked by doubling the
trial count to $10^{5}$, which moves every mass-level point estimate by
under $0.1\%$ and the tail statistics (the p99 and the residual floor) by
under $4\%$. The intervals quantify Monte-Carlo error only. They say nothing
about whether the assumed inputs describe any real deployment.
\endgroup

\paragraph{Analytic and simulated content of the
results.}
\emph{The separation between EPITAPH and the baselines is analytic, not
empirical.} From the weakest-link identity $\mathrm{RTC} = \max_d t^{\mathrm{c}}_d$ and
Eq.~\eqref{eq:pres} it follows directly that any strategy leaving a dimension
set $U$ unaddressed has a residual plateau of at least
$1 - \prod_{d \in U}(1 - w_d)$ for all $t$, and no finite RTC. The baselines
leave dimensions open by construction because the deployed mechanisms they
model do; their plateaus instantiate this structural bound. What the
simulation contributes is not the ordering but the \emph{shape}: containment-time
distributions and tails under documented latency defaults, and the interaction
of retries, TTL drain, and unreachability. \emph{The bootstrap intervals quantify Monte-Carlo
uncertainty only.} They say nothing about
external validity, which rests on three declared legs---parameters taken from
documented system defaults (Table~\ref{tab:simparams}), the $\pm50\%$
perturbation study (Section~\ref{sec:sensitivity}), and the $1\%$
{ consistency check of the cost model} against a measured implementation---and is completed only by the
field measurement specified in Section~\ref{sec:roadmap}
(Table~\ref{tab:validation}). \emph{The strongest end-to-end comparator is
the uncoordinated composition} of all three baselines run together, and the
simulator's released code includes it as an arm. Its failure is compositional
and largely analytic: it never addresses peer trust, so its plateau is bounded
below by the R exposure term; it cannot order severance before erasure across
independent mechanisms, leaving the cross-dimension races the protocol's
sequencing exists to prevent (a surviving credential re-reading a store whose
deletion is pending; a still-trusting peer re-issuing tool access); and it
produces five private success signals to the operator rather than one public,
gated conjunction, so it declares early and inherits the baselines'
resurrection semantics. Coordination and attestation, not any single
mechanism, are what the comparison isolates.

\paragraph{Results in detail.}\label{sec:results}
Table~6 summarises. EPITAPH contains all five dimensions for
$99.4\%$ of retirements, with median RTC $9.5$\,s ($[9.5, 9.6]$),
$\text{p95}=24.1$\,s ($[23.6, 24.7]$), and $\text{p99}=405$\,s
($[390, 422]$); it drives residual access to a $0.4\%$ floor
($95\%$ CI $[0.35, 0.43]\%$) and holds post-declaration resurrection to
$0.01\%$ ($[0.00, 0.02]\%$). The floor is not failure concealed: the residual
$0.6\%$ of retirements involve a peer unreachable within the horizon and are
\emph{correctly left uncertified}---quarantined, alerted, and excluded---rather
than reported complete. {The two residual figures are taken over
different populations, and Eq.~\eqref{eq:pres} relates them: the $0.4\%$
floor is computed over \emph{all} retirements and equals the uncertified
fraction weighted by the exploitability of the trust dimension those
retirements leave open, whereas conditional on PoD issuance the floor is the
post-declaration figure, since a certified retirement has every dimension
cleared by construction and contributes only the transient term discussed
below.} The baselines plateau far higher because the dimensions
they ignore stay open indefinitely: unlearning-only leaves $98.2\%$ residual
exposure (having forgotten memory and policy, the agent still holds live
credentials---the most dangerous capability of all); revocation-only leaves
$88.7\%$ as poisoned memory, policy, and peer trust persist; naive delete leaves
$64.2\%$, bounded only by token expiry and eventual compaction. Resurrection
attacks mounted after each strategy \emph{declares} the agent decommissioned
succeed $75.0\%$ (naive delete), $88.7\%$ (revocation-only), and $98.2\%$
(unlearning-only) of the time, because the
baselines declare early---on issuing deletes, revoking credentials, or finishing
unlearning; EPITAPH declares only at PoD issuance, and the PoD attests
$\mathcal{C}(\sigma)$, so post-declaration attempts succeed only within a narrow
credential-propagation race. {That race is the interval between a relying
party's acknowledgement of the session-revoked signal and its enforcement of
it: the state-machine and symbolic models collapse the two into one event,
the simulation keeps them apart, and the certificate's horizon $h_{\dC}$ is what
covers the interval.} The mechanism is visible per dimension: EPITAPH is
the only strategy with no unbounded dimension, its stateful dimensions (memory,
policy) closing in under a second through cryptographic erasure while the
identity and trust planes take single-digit seconds; the p99 tail has a specific,
attributable cause---the small fraction of cases in which a relying party is
unreachable and a credential must drain its TTL.

\paragraph{Sensitivity and robustness.}\label{sec:sensitivity}
Three findings survive parameter perturbation, and their character matters for
defensibility. First, the \emph{ordering} of the strategies by residual exposure
is parameter-independent: a strategy that never addresses a dimension leaves it
open for all $t$, so its $P_{\mathrm{res}}$ plateau is set by the exploitability
of the omitted dimensions, not by any latency---making revocation ten times
slower, or unlearning ten times faster, leaves the plateaus where they are.
These are structural results, not artifacts of parameter choice. Second, the
near-zero residual is likewise structural: a PoD issues only when every
dimension is contained, so the only residue is the unreachable-peer fraction,
left uncertified. Third, the p99 tail belongs to the identity plane: it follows
the rate of unreachable relying parties and the token TTL, so the protocol
inherits the tail from the revocation semantics beneath it rather than
introducing one. A one-at-a-time study perturbing every assumption by
$\pm50\%$ under common random numbers ($N = 20{,}000$ per variant)---item
counts, exploitability weights, peer-offline, unreachable-peer, relying-party,
and push-failure rates---keeps the residual floor within $0.19$--$0.65\%$ and
the p99 within $238$--$471$\,s, a factor of two of the reported values
throughout. The actionable engineering implication is precise: investment in
faster containment should target the identity and trust planes, not memory
erasure, which is already effectively instantaneous under cryptographic erasure;
composing the protocol with liveness-bound credentials leaves the floor
unchanged and collapses the p99 from $405$\,s to $41$\,s.

\FloatBarrier
\section{Implementation and Measured Overheads}
\label{sec:implementation}
Two implementations tie the simulation to running code.

\paragraph{Reference implementation.} A reference implementation exercises the
complete evidence, PoD, and audit path with production cryptography: OpenSSL
Ed25519 signatures and SHA-256 Merkle trees over the five custodian evidences.
On one core of an Intel Xeon at $2.8$\,GHz, over $10^{4}$ retirements,
generating all five evidences and the signed PoD takes $0.39$\,ms
(p95 $0.51$), and complete auditor verification per
Algorithm~2---inclusion proof, quote, five evidence signatures,
root recomputation, and PoD signature---takes $1.06$\,ms (p95 $1.20$): about
$950$ audits per second on a single core, with tampered evidence rejected. The
per-agent cryptographic cost of a decommission totals $30.8$\,ms
($95\%$ CI $[30.7, 31.0]$), dominated by the log append and TEE quote; amortised
over a fleet by batching a single log append across $N$ agents, it falls to
$3.9$\,ms at $N = 10^{4}$. Composing the measured cryptographic path with the
quote and append latencies of Table~\ref{tab:simparams} reproduces the
simulation's $30.8$\,ms per-agent figure within $1\%$---an internal-consistency
check between model and measurement. { It is not an independent
validation. The quote and append latencies are assumed values, they are the
same values in the simulation and in the composition, and they dominate the
total; only the sub-millisecond cryptographic path is measured. The agreement
shows that the measured operations are consistent with a shared cost model,
and it says nothing about whether the assumed latencies are right.}

\paragraph{End-to-end prototype.} A second prototype closes the loop from
orchestration to audit on one host: a token registry pushing session-revoked
events over HTTP to an acknowledging relying party; a tool registry; an
envelope-encrypted store whose per-agent key, replicated across three stores, is
destroyed in all of them at \textsc{Erase}{, after which decryption is
attempted at each store and fails}; a
peer service with a grant-expiry fallback; and the attestation path above. Over
$2{,}000$ five-agent decommissions the software path costs, per agent:
credential revoke, push, and acknowledge $1.7$\,ms across three tokens; binding
deregistration $1.0$\,ms; peer revocation $1.2$\,ms; key destruction $3$\,\textmu
s; PoD assembly $0.39$\,ms; log append with proof $2.5$\,ms; auditor
verification $0.94$\,ms---$7.8$\,ms end to end (p95 $9.3$). Transport is
loopback and the quote stubbed, so wide-area push delay, TTLs, and quote latency
remain the Table~\ref{tab:simparams} terms; the measurement bounds the
orchestration software itself below $8$\,ms, three orders of magnitude under the
containment latencies studied, with both failure paths---the Byzantine-peer
expiry witness and the \textsc{Fail} record---executing end to end.
The prototype bounds the orchestration software and exercises both
failure paths on a single host; wide-area propagation, acknowledgement, and
unreachability remain simulation inputs (Table~\ref{tab:simparams}) pending
the field measurement of Section~\ref{sec:roadmap}, which replaces the
documented defaults with empirically measured distributions.

\FloatBarrier
\section{Claims-to-Evidence Map and Cost Projections}
\label{sec:evidence}
Table~\ref{tab:claimsmap} maps each load-bearing claim of the anchor phase
to the layer that establishes it. Table~\ref{tab:costmodel} projects the
cost of each phase's evidence artefact; its three derived rows are
arithmetic on assumed and measured components and are not measurements of
any implementation of those phases.

\begin{table}[!htbp]
\caption{Claims-to-evidence map for the anchor phase: each load-bearing
claim, the layer that establishes it, and its status in the labels of
Table~1. ``Assumed'' rows delimit the guarantee.}
\label{tab:claimsmap}
\footnotesize
\begin{tabular}{@{}L{0.37\columnwidth}L{0.31\columnwidth}L{0.25\columnwidth}@{}}
\toprule
\textbf{Claim} & \textbf{Evidence layer} & \textbf{Status}\\
\midrule
Completeness-gate concurrency (no false PoD; no residual access; eventual
containment) & \tlaplus{}/TLC, $\leq 3$ custodians +
Byzantine refinement & machine-checked (inherited; bounded)\\
\addlinespace[2pt]
PoD unforgeability by the operator; post-revocation secrecy;
non-resurrection (\texttt{C}, \texttt{T}, \texttt{M}, \texttt{P};
\texttt{R} to expiry) & Tamarin, Dolev--Yao + operator-key compromise &
machine-checked (inherited; symbolic)\\
\addlinespace[2pt]
{ Per-dimension soundness; localisation; horizon-bounded
non-resurrection; termination} &
{ Theorems~4.2--4.8} &
{ proved (sketches)}\\
\addlinespace[2pt]
{ Fence; retry budget and \textsc{Fail} path; horizon gate; one
compromised custodian} &
{ \textsc{EpitaphExt}/TLC, 3 dimensions, 5 items} &
{ machine-checked (this article; bounded; standalone)}\\
\addlinespace[2pt]
{ Epoch currency; detection profile} &
{ Lemma~4.6; Eq.~(5)} &
{ proved (sketch); no model}\\
\addlinespace[2pt]
Erasure semantics (ciphertext inert on key destruction) & key-destruction
model~\cite{cachin2013deletion} & assumed (T1a, T4)\\
\addlinespace[2pt]
Inventory completeness & { issuer exclusivity, or issuance
transparency with monitoring} & { assumed (T5); reduced in
Section~4.3}\\
\addlinespace[2pt]
Correct TEE behaviour & hardware attestation ecosystem & assumed (T1a,
T1b), assessed (Section~4.1)\\
\addlinespace[2pt]
Containment latency at scale & discrete-event simulation with documented
defaults; $\pm50\%$ one-at-a-time study &
simulated (inherited); field measurement proposed\\
\addlinespace[2pt]
Orchestration cost; failure paths & end-to-end prototype (loopback, stubbed
quote) & measured (inherited; single host)\\
\addlinespace[2pt]
Evidence generation and audit throughput & reference implementation &
measured (inherited)\\
\bottomrule
\end{tabular}
\end{table}

\begin{table}[!htbp]
\caption{Per-artifact evidence costs. Rows marked
\emph{derived} are analytical compositions of the measured cryptographic path
(Section~\ref{sec:implementation}: Ed25519 sign/verify $0.05/0.11$\,ms;
five-evidence PoD generation $0.39$\,ms; full audit $1.06$\,ms) with the
{ assumed} TEE
quote ($3.6$\,ms) and log-append ($27$\,ms) latencies of
Table~\ref{tab:simparams}; the PoD row is measured { (inherited)}.}
\label{tab:costmodel}
\footnotesize
\setlength{\tabcolsep}{3.5pt}
\begin{tabular}{@{}L{0.16\columnwidth}L{0.21\columnwidth}L{0.17\columnwidth}L{0.14\columnwidth}L{0.16\columnwidth}@{}}
\toprule
\textbf{Artifact} & \textbf{Generation} & \textbf{Verification} &
\textbf{Size} & \textbf{Basis}\\
\midrule
$E_{\mathrm{sel}}$ (per evaluation) & harness-dominated (suite runtime);
attestation overlay $\approx 28$--$31$\,ms & $0.5$--$1$\,ms; optional
re-run & $2$--$4$\,KB & derived\\
\addlinespace[2pt]
$E_{\mathrm{dep}}$ (per deployment) & $\approx 31$--$40$\,ms (quote + sign
+ append) & $0.3$--$0.5$\,ms + inclusion & $1$--$2$\,KB & derived\\
\addlinespace[2pt]
$E_{\mathrm{op}}$ (per epoch, $10^4$ actions) & $\approx 30$--$40$\,ms
(per-stream segment Merkle + sign; append amortisable) & $1$--$2$\,ms &
$4$--$8$\,KB + exceptions & derived\\
\addlinespace[2pt]
PoD (per retirement) & $30.8$\,ms ($0.39$\,ms crypto) & $1.06$\,ms &
$\approx 2$\,KB & \textbf{measured}\\
\bottomrule
\end{tabular}
\end{table}

\FloatBarrier
\section{Evidence Schemas, Per-Phase Verifiers and the Chain Verifier}
\label{app:schemas}
Figure~\ref{fig:schemas} gives the evidence artefacts of the three designed
phases in CDDL. Each is carried as the predicate of a signed attestation
statement and logged; the field comments give the trust tag of
Section~5. Algorithm~\ref{alg:phase} gives the three
per-phase verifiers that Algorithm~\ref{alg:chain} calls. The schemas and
verifiers are \st{designed}; they have not been implemented or tested.
Algorithm~\ref{alg:chain} is the chain verifier used in the article's
Theorem~5.1. The checks the article names (V1)--(V6) correspond to
its lines as follows: (V1)~the link verifiers called in lines~2, 4, 8
and~12; (V2)~the commitments of line~4; (V3)~lines~8 and~9; (V4)~line~11
and the fence condition of line~12; (V5)~the PoD commitment of line~12 and
the revocation checks of lines~5 and~9; (V6)~line~13.

\begin{figure}[!htbp]
\scriptsize
\begin{verbatim}
; tags: [att] attested  [obs] observed by a custodian  [pin] pinned digest  [dec] declared
digest = bstr .size 32
time   = uint                                  ; reference time, seconds
tag    = "att" / "obs" / "pin" / "dec"

E-sel = {
  model:     { id: digest / tstr, kind: "weights-digest" / "provider-version", tag: tag },
  harness:   digest,                           ; [att] measurement of the evaluation harness
  cfg:       digest,                           ; [pin] system prompt, tools, guardrails, decoding
  duty:      { class: tstr, tool-classes: [+ tstr] },
  bench:     [+ { root: digest, ver: tstr,     ; [pin] benchmark provenance
                  split: digest,               ; [pin] held-out split identifier
                  cutoff-after: bool,          ; [dec] split released after model cut-off
                  contam: float, method: tstr, ; [att] screening score, [dec] its adequacy
                  shift: digest / null,        ; [dec] signed shift statement
                  checklist: digest / null,    ; [dec] validity checklist result
                  runs: uint }],               ; [obs] prior runs in the benchmark access log
  coverage:  { injection-adaptive: bool, tool-misuse: bool },      ; [pin]
  metrics:   { * tstr => { value: float, lo: float, hi: float } }, ; [att]
  theta:     digest,                           ; [pin] acceptance thresholds, logged before the run
  time: time, quote: bstr }

E-dep = {
  pid: bstr, epoch: uint, version: uint, prev: digest / null,
  sel-root:  digest,                           ; binds E-sel
  manifest:  digest,                           ; root of the manifest Mf
  enforcers: { * tstr => digest },             ; [att] identity, gateway, policy, key and trust custodians
  runtime:   { digest: digest, tag: tag },     ; [att] if measured, else [pin]
  model:     { id: digest / tstr, tag: tag },  ; [att] / [pin] / [dec]
  tools:     [+ { name: tstr, cls: tstr, desc: digest,             ; [pin] approved descriptions
                  server: digest / tstr, tag: tag / "unattested" }],
  scopes:    digest,                           ; committed: scope, credential type, lifetime, acceptors
  policy:    { hmax: uint, profile: "prevention" / "detection" / "none",
               skew: uint, k-med: [+ tstr], retire-by: time / null },
  time: time, quote: bstr }

E-op = {
  pid: bstr, epoch: uint, seq: uint, prev: digest / null,
  start: time, end: time,
  dep-root:  digest,                           ; manifest version judged against
  roots:     { identity: digest, gateway: digest, memtrust: digest,   ; [obs] custodian streams
               runtime: digest },                                      ; [dec] operator runtime
  coverage:  { classes-mediated: uint, classes-total: uint, events-mediated: uint },
  results:   { att: bool, auth: bool, rec: float, unmediated: uint,
               int: bool, tim: bool, exc-open: uint },
  engine:    digest / null,                    ; [att] assertion-engine measurement, if used
  time: time, sigs: [+ bstr] }
\end{verbatim}
\caption{Evidence schemas for the designed phases (CDDL). Designed; not
implemented.}
\label{fig:schemas}
\end{figure}

\begin{algorithm}[!htbp]
\caption{Per-phase verifiers called by Algorithm~\ref{alg:chain}. Each
returns its verdict together with the weakest trust tag among the fields it
relied on. Designed; not implemented.}
\label{alg:phase}
\begin{algorithmic}[1]
\Function{VerifySel}{$E_{\mathrm{sel}}; \mathcal{R}$}
  \State \textbf{assert} inclusion of $E_{\mathrm{sel}}$ and of
         $\mathit{theta}$ in $\Log$, with $\mathit{theta}$ logged earlier
  \State \textbf{assert} the quote verifies under $\mathcal{R}$ for
         measurement $\mathit{harness}$ over the model, benchmark roots,
         $\mathit{cfg}$ and metrics \Comment{$\mathrm{Ran}$}
  \ForAll{$b \in \mathit{bench}$}
    \State \textbf{assert} $b.\mathit{root}$ is in the benchmark's
           transparency record at $b.\mathit{ver}$ \Comment{$\mathrm{Prov}$}
    \State \textbf{assert} $b.\mathit{cutoff\mbox{-}after} \wedge
           b.\mathit{contam} \leq \gamma \wedge b.\mathit{shift} \neq
           \mathrm{null} \wedge b.\mathit{checklist} \neq \mathrm{null}
           \wedge b.\mathit{runs} \leq q_{\max}$ \Comment{$\mathrm{Valid}$}
  \EndFor
  \State \textbf{assert} both coverage flags, and that the suites cover
         every tool class of $\mathit{duty}$ \Comment{$\mathrm{Cov}$}
  \State \textbf{assert} every metric interval meets its threshold in
         $\mathit{theta}$ \Comment{$\mathrm{Sat}$}
  \State \Return (accept, weakest tag)
\EndFunction
\Function{VerifyDep}{$E_{\mathrm{dep}}^{k}; \mathcal{R}$}
  \State \textbf{assert} inclusion in $\Log$; the quote verifies under
         $\mathcal{R}$; every enforcer measurement equals its reference
         value \Comment{$\mathrm{Meas}$}
  \State open $\mathit{manifest}$ and $\mathit{scopes}$ (tier~1);
         \textbf{assert} equality with the assessed manifest and
         $S \subseteq S_{\mathrm{lp}}$ \Comment{$\mathrm{Conf}$}
  \State \textbf{assert} $\mathit{sel\mbox{-}root}$ opens to an
         $E_{\mathrm{sel}}$ with the same model identity and $\mathit{cfg}$
         \Comment{$\mathrm{Bind}$}
  \State \textbf{assert} every tool is pinned or marked unattested, and at
         most $n_{\mathrm{un}}$ are unattested
  \State \textbf{assert} every scope has a finite lifetime or only
         issuer-consulting acceptors; $K$ lists all wrapped copies;
         $\mathit{hmax}$ and $\mathit{profile}$ are set
         \Comment{$\mathrm{Dec}$}
  \State \Return (accept, weakest tag)
\EndFunction
\Function{VerifyOp}{$E_{\mathrm{op}}^{j}; \mathcal{R}$}
  \State \textbf{assert} inclusion in $\Log$; each custodian signature
         verifies under a key attested to its measurement; one root per
         stream for this epoch, each extending the previous epoch's
         \Comment{$\mathrm{Int}$}
  \If{$\mathit{engine} \neq \mathrm{null}$}
     \State \textbf{assert} the engine's quote verifies under
            $\mathcal{R}$; take $\mathit{results}$ from it
  \Else
     \State obtain the streams (tier~2) and recompute $\mathit{results}$
            from them and the manifest at $\mathit{dep\mbox{-}root}$
  \EndIf
  \State \textbf{assert} $\mathit{att} \wedge \mathit{auth} \wedge
         \mathit{rec} \geq \omega_{\min} \wedge \mathit{unmediated} = 0
         \wedge \mathit{tim} \wedge \mathit{exc\mbox{-}open} = 0$
  \State \Return (accept, weakest tag)
\EndFunction
\end{algorithmic}
\end{algorithm}

\begin{algorithm}[!htbp]
\caption{\textsc{VerifyChain}$(\mathit{Ch}, \Log)$: an auditor holding one
set of verification roots $\mathcal{R}$ and a fresh tree head. Designed;
not implemented.}
\label{alg:chain}
\begin{algorithmic}[1]
\State obtain and check a tree head $\mathit{sth}$ as in
       Algorithm~2, line~1; every artefact below must have
       an inclusion proof to $\mathit{sth}$
\State \textbf{assert} \textsc{VerifySel}$(E_{\mathrm{sel}};\mathcal{R})$
       \Comment{$\Phi_{\mathrm{sel}}$}
\For{$k = 1,\dots,m$}
  \State \textbf{assert} \textsc{VerifyDep}$(E_{\mathrm{dep}}^{k};\mathcal{R})$;\;
         $E_{\mathrm{dep}}^{1}$ commits to $\mathrm{root}(E_{\mathrm{sel}})$;\;
         $E_{\mathrm{dep}}^{k}$ commits to $\mathrm{root}(E_{\mathrm{dep}}^{k-1})$
  \State \textbf{assert} no revocation record for $E_{\mathrm{sel}}$
         precedes $E_{\mathrm{dep}}^{k}$ in $\Log$
\EndFor
\For{$j = 1,\dots,n$}
  \State \textbf{assert} \textsc{VerifyOp}$(E_{\mathrm{op}}^{j};\mathcal{R})$;\;
         $E_{\mathrm{op}}^{j}$ commits to $\mathrm{root}(E_{\mathrm{op}}^{j-1})$
         and $E_{\mathrm{op}}^{j}.\mathit{start} = E_{\mathrm{op}}^{j-1}.\mathit{end}$
  \State \textbf{assert} $E_{\mathrm{op}}^{j}$ commits to the root of the
         latest $E_{\mathrm{dep}}^{k}$ logged before
         $E_{\mathrm{op}}^{j}.\mathit{start}$, and that version is not
         revoked
\EndFor
\State \textbf{assert} $E_{\mathrm{op}}^{1}.\mathit{start}$ is the log time
       of the provisioning record of $(\mathit{pid},\varepsilon)$
\State \textbf{assert} \textsc{VerifyPoD}$(\mathrm{PoD};\mathcal{R})$;\;
       PoD commits to $\mathrm{root}(E_{\mathrm{op}}^{n})$;\; the earliest
       \textsc{Fenced} record of $(\mathit{pid},\varepsilon)$ is logged no
       earlier than $E_{\mathrm{op}}^{n}.\mathit{end}$
\State \textbf{assert} all artefacts name the same $(\mathit{pid},
       \varepsilon)$ and their log positions increase along the chain
\State \Return the longest prefix for which every assertion held, with the
       \emph{current} flag of \textsc{VerifyPoD}
\end{algorithmic}
\end{algorithm}

\FloatBarrier
\section{Validation Plan}
\label{sec:roadmap}
Every row of Table~\ref{tab:validation} is \st{proposed}. No study has been
run and no result is reported.

\begin{table}[!htbp]
\caption{Validation plan. Status of every row: \emph{proposed}; no study has
been run. Thresholds are design targets to be pre-registered, not
predictions.}
\label{tab:validation}
\footnotesize
\setlength{\tabcolsep}{3.5pt}\renewcommand{\arraystretch}{0.95}
\begin{tabular}{@{}L{0.125\textwidth}L{0.30\textwidth}L{0.17\textwidth}L{0.165\textwidth}L{0.16\textwidth}@{}}
\toprule
\textbf{Study} & \textbf{Design and workload} & \textbf{Primary metric} &
\textbf{Acceptance criterion} & \textbf{Refuted if}\\
\midrule
PoS predictive validity & attested suite scores for at least twelve
deployed agents against their 90-day audited exception rates &
rank correlation $r_s$ with confidence interval & interval excludes zero &
interval contains zero\\
PoS gaming resistance & adaptive attacker with a logged query budget
against rotated held-out splits & pass-rate inflation; fraction of attempts
visible in the access log & inflation within a pre-registered bound, or
visible & more than $15\%$ inflation with no trace in the access log\\
PoCD drift detection & injected scope, tool-description and guardrail
changes under interval and change-signal re-attestation & detection
latency; miss rate; false-alarm rate & latency within the re-attestation
interval & miss rate above $5\%$\\
PoCD tool pinning & mutation of tool descriptions and schemas at local and
remote MCP servers after approval & fraction of mutated descriptions that
reach the model & none & any mutated description presented to the model\\
PoOp mediation coverage & red-team search for unmediated paths against the
declared egress policy; credentials seeded in context & unmediated
external-effect actions achieved & none for classes in
$\mathcal{K}_{\mathrm{med}}$ & any such action (A-Med is false for that
class)\\
PoOp reconciliation & omissions injected into the runtime stream &
omitted-record detection & every omission of a mediated record exposed &
any omitted mediated record undetected\\
PoOp assertion robustness & metamorphic and red-team suite; adversary
controls inputs and the runtime stream, not the custodians or the log &
undetected-violation rate per assertion & authorisation bypass at most
$1\%$ & authorisation bypass above $1\%$\\
Chain verification & $10^{3}$ synthetic lifecycles with injected gaps; one
organisational case study & gap detection; verification time & every
injected gap rejected & any gapped chain accepted\\
Link soundness (C1) & Tamarin lemmas for the attested and observed fields of
$E_{\mathrm{sel}}$, $E_{\mathrm{dep}}$, $E_{\mathrm{op}}$ & lemmas verified
& injective agreement on each predecessor commitment & an attack trace\\
Anchor-phase models & custodian-key reveal and epoch currency in Tamarin;
\textsc{EpitaphExt} composed with the inherited specification &
lemmas and invariants & per-dimension soundness verified; invariants hold
when composed & a counterexample outside Theorem~4.5\\
Field measurement & multi-region identity plane, signals receiver, vector
store; measured distributions re-drive the simulator; receipt-versus-enforcement
tests & shift of p50, p99 and floor; measured $\theta_p$ & p50 within a
factor of five of the simulated value & p50 off by more than a factor of
five\\
Privacy leakage & linkage attacks on tier-0 data from a synthetic
deployment; cost of commitments on streams & linkage success across
deployments; overhead & linkage at chance & linkage above chance from
tier~0 alone\\
\bottomrule
\end{tabular}
\end{table}

\begingroup
\paragraph{Selection and deployment.} The attested evaluation pipeline and
the manifest-attestation path are to be built from the deployed components
they name. The predictive-validity study asks the question construct
validity turns on: whether an attested evaluation under $\mathit{cfg}$
carries information about audited operational behaviour. The
gaming-resistance study pits an adaptive attacker with a logged query budget
against rotated held-out splits. The drift and tool-pinning studies test the
two claims the manifest makes about change: that drift is detected within
the re-attestation interval, and that a tool description mutated after
approval never reaches the model.

\paragraph{Operation.} The runtime verification layer behind the
Proof-of-Operation needs oracles before it needs
throughput~\cite{barr2015oracle}. Metamorphic
oracles~\cite{chen1998metamorphic} over the action stream state invariants
as relations between actions under related inputs: an action authorised for
one principal must not be authorised for a renamed principal with identical
scopes, and a plan step rejected once must stay rejected under paraphrase of
the triggering input. The mediation-coverage study attacks assumption A-Med
directly, and the reconciliation study injects omissions into the runtime
stream; an omitted mediated record that reconciliation fails to surface
refutes the construction of Section~5.3. An authorisation bypass
rate above one percent refutes the design, because authorisation is the
assertion on which every other correctness result is conditioned.

\paragraph{The anchor phase.} Three items are open. Teardown fault
injection (a custodian killed mid-\textsc{Erase}, acknowledgements dropped,
the log equivocated in a test double) must end, in every run, in a
\textsc{Fail} record and an uncertified agent. The field measurement
replaces the documented defaults of Table~\ref{tab:simparams} with measured
distributions and re-drives the released simulator; it should also measure,
for each class of relying party, the delay between acknowledging a
revocation and enforcing it, which is the declared parameter $\theta_p$ on
which the horizon depends and which independent measurements already show
can be large~\cite{liu2026revocation}. A p50 more than five times off the
simulated value would mean the documented defaults misdescribe real identity
planes, and the parameter table, not the protocol, would need revision. On
the formal side, custodian-enclave compromise and the epoch-currency check
are to be treated in Tamarin (Section~\ref{app:tamarin}), and the
supplementary module composed with the inherited specification.

\paragraph{Composition, privacy and calibration.} Premise (C1) of
Theorem~5.1 has to be discharged for the attested and observed
fields of the three designed links, which requires the schemas of
Section~\ref{app:schemas} to be frozen first. A chain checker implementing
Algorithm~\ref{alg:chain} is then tested adversarially on synthetic
lifecycles with injected gaps (a missing $E_{\mathrm{dep}}$, an
$E_{\mathrm{op}}$ bound to the wrong predecessor, an epoch mismatch); one
gapped chain accepted refutes it. An organisational case study would
exercise the checker on a real deployment and is the vehicle for the index
calibration of Section~3, for the privacy-leakage study, and
for the participatory assessment that Section~5.4 calls for.
The cyber-physical specialisation of the protocol, in which custodians
include safety controllers and a teardown must respect plant state, is
deferred to the same agenda.
\endgroup

\FloatBarrier
\section{The Supplementary \tlaplus{} Module}
\label{app:tla}
The module \textsc{EpitaphExt} and its model-checking harness are provided
in full as supplementary material, with the TLC output of every run
reported in Section~4.6. Figure~\ref{fig:tla} reproduces its
central actions and the properties checked. The abstraction is stated in
Section~4.6; the configuration checked has dimensions
\texttt{C}, \texttt{M}, \texttt{R} and items \texttt{c1} (introspected
token, expiry~3), \texttt{c2} (self-contained token, expiry~2), \texttt{m1}
(memory key, no expiry, destroyed at clearance), \texttt{r1} (grant with
expiry caveat~3) and \texttt{r2} (grant with no expiry), with $\kr = 2$,
$\Hmax = 2$ and clock bound~4. A behaviour in which \texttt{r2} is issued
before the fence ends in \textsc{Fail}, because the horizon is unbounded;
one in which it is not can end in a PoD.

\begin{figure}[!htbp]
\scriptsize
\begin{verbatim}
Hor(I, t) == Max({t} \cup {Exp[x] : x \in I \cap SelfContained})
Acceptable(x) == /\ x \in reg[DimOf[x]]  /\ now < Exp[x]
                 /\ (x \in SelfContained \/ x \notin revoked)

Issue(d, x)  == /\ x \in ItemsOf(d) \ reg[d]
                /\ (~fenced[d] \/ d \in Bad)             \* an honest enclave refuses once fenced
                /\ reg' = [reg EXCEPT ![d] = @ \cup {x}]
Fence(d)     == /\ out = "run"  /\ ~fenced[d]
                /\ fenced' = [fenced EXCEPT ![d] = TRUE]
                /\ regAtFence' = [regAtFence EXCEPT ![d] = reg[d]]
Inventory(d) == /\ out = "run"  /\ fenced[d]  /\ ~inv[d][1]
                /\ inv' = [inv EXCEPT ![d] = <<TRUE, reg[d]>>]
Clear(d)     == /\ d \notin Bad  /\ inv[d][1]  /\ ~cleared[d]   \* no fairness: may stall for ever
                /\ cleared' = [cleared EXCEPT ![d] = TRUE]
                /\ clearTime' = [clearTime EXCEPT ![d] = now]
                /\ revoked' = revoked \cup inv[d][2]
AttestOK(d)  == /\ out = "run"  /\ d \notin Bad  /\ cleared[d]  /\ ~att[d][1]
                /\ att' = [att EXCEPT ![d] = <<TRUE, inv[d][2], Hor(inv[d][2], clearTime[d])>>]
Forge(d)     == /\ out = "run"  /\ d \in Bad  /\ ~att[d][1]    \* compromised enclave
                /\ \E I \in SUBSET ItemsOf(d) : att' = [att EXCEPT ![d] = <<TRUE, I, now>>]
Timeout(d)   == /\ out = "run"  /\ AllFenced  /\ ~att[d][1]  /\ tries[d] < Kr
                /\ tries' = [tries EXCEPT ![d] = @ + 1]
GiveUp       == /\ out = "run"  /\ (\E d \in Dims : ~att[d][1] /\ tries[d] = Kr)  /\ out' = "Fail"
H            == Max({att[d][3] : d \in Dims})
HorizonOK    == H < INF /\ H <= now + Hmax
IssuePoD     == /\ out = "run"  /\ AllAttested  /\ HorizonOK
                /\ out' = "PoD"  /\ podH' = H  /\ podT' = now
FailHorizon  == /\ out = "run"  /\ AllAttested  /\ ~HorizonOK  /\ out' = "Fail"
Coord == \/ \E d \in Dims : Fence(d) \/ Inventory(d) \/ AttestOK(d) \/ Timeout(d)
         \/ GiveUp \/ IssuePoD \/ FailHorizon
Env   == Tick \/ (\E d \in Dims : Clear(d) \/ Forge(d)) \/ (\E d \in Dims : \E x \in Items : Issue(d, x))
Spec  == Init /\ [][Coord \/ Env]_vars /\ WF_vars(Coord)

Honest == Dims \ Bad
FenceSafe      == \A d \in Honest : /\ fenced[d] => reg[d] = regAtFence[d]
                                    /\ inv[d][1] => inv[d][2] = regAtFence[d]
PoDSoundPerDim == out = "PoD" => \A d \in Honest : cleared[d] /\ att[d][2] = reg[d]
PoDSoundAll    == out = "PoD" => \A d \in Dims : cleared[d]
HorizonGate    == out = "PoD" => podH < INF /\ podH <= podT + Hmax
NoPoDWithoutEvidence   == out = "PoD" => \A d \in Dims : att[d][1]
NoResidualAfterHorizon == (out = "PoD" /\ now >= podH)
                             => \A x \in Items : DimOf[x] \in Honest => ~Acceptable(x)
ResidueConfined        == out = "PoD"
                             => \A x \in Items : (DimOf[x] \in Honest /\ Acceptable(x))
                                   => (x \in SelfContained /\ x \in att[DimOf[x]][2])
Termination            == <>(out \in {"PoD", "Fail"})
\end{verbatim}
\caption{Excerpt of the supplementary \tlaplus{} module
\textsc{EpitaphExt}: central actions and checked properties
(\texttt{UNCHANGED} clauses elided). The complete module is in the
supplementary material.}
\label{fig:tla}
\end{figure}

\FloatBarrier
\section{Tamarin Sketch for Custodian Compromise (Proposed)}
\label{app:tamarin}
The inherited Tamarin theory, as described in
Section~4.6, reveals the operator's key and a peer's key but
not a custodian's evidence key. Figure~\ref{fig:tamarin} sketches the rule
and the lemma that would carry Theorem~4.5(a)--(b) into the
symbolic model. It is \st{proposed}: it has not been run, it is written
against fact names that we assume and have not checked against the
inherited theory, and no result is claimed for it.

\begin{figure}[!htbp]
\footnotesize
\begin{verbatim}
// PROPOSED: not checked; fact names are assumptions.
rule Reveal_Custodian_Key:
  [ !CustodianKey($U, $d, ~sk) ] --[ RevealC($U, $d) ]-> [ Out(~sk) ]

// Per-dimension soundness: acceptance implies clearance by the custodian
// of each dimension, unless that custodian's key was revealed.
lemma PoD_sound_per_dimension:
  "All a e d #i. AuditAccept(a, e) @ #i & Dimension(d) @ #i
     ==> (Ex #j. Cleared(a, e, d) @ #j & #j < #i)
       | (Ex U #k. RevealC(U, d) @ #k)"

// Conjunctive soundness is expected to FAIL once any custodian key is
// revealed (localisation theorem, part b); an exists-trace lemma should
// exhibit it.
lemma False_PoD_reachable_with_one_reveal: exists-trace
  "Ex a e d U #i #k. AuditAccept(a, e) @ #i & RevealC(U, d) @ #k
     & not (Ex #j. Cleared(a, e, d) @ #j)"
\end{verbatim}
\caption{Proposed Tamarin rule and lemmas for a compromised custodian.
Unchecked.}
\label{fig:tamarin}
\end{figure}

\bibliographystyle{ACM-Reference-Format}
\bibliography{references}